\documentclass[aps,prd,onecolumn,amsmath,amssymb,nofootinbib,11pt]{revtex4-2}

\usepackage{graphicx}
\usepackage{hyperref}
 \hypersetup{
     colorlinks=true,
     linkcolor=black,
     filecolor=blue,
     citecolor=blue,
     urlcolor=cyan,
     pdfencoding=auto,
     pdftitle={Geodesics of the three-charge rotating AdS black hole in five dimensions in closed form},
     pdfauthor={\"Ozg\"ur Sar\i o\u{g}lu},
     }

\newcommand{\Xir}{\Xi_r}
\newcommand{\Xia}{\Xi_a}
\newcommand{\Xib}{\Xi_b}
\newcommand{\rhs}{\rho^{2}}
\newcommand{\chit}{\chi}
\newcommand{\Dth}{\Delta_\theta}
\newcommand{\Ecal}{{\mathcal E}}
\newcommand{\eps}{\varepsilon}
\newcommand{\Rcal}{{\mathcal R}}
\newcommand{\Tcal}{{\mathcal T}}
\newcommand{\Kcal}{{\mathcal K}}
\newcommand{\ph}{\varphi}
\newcommand{\dd}{\mathrm{d}}

\newcommand{\Dr}{\Delta_r}
\newcommand{\gh}{\widehat{g}}
\newcommand{\Qcal}{{\mathcal Q}}

\newcommand{\Sig}{\Sigma}
\newcommand{\Omg}{\Omega}
\newcommand{\gzero}{\widehat{g}^{\,(0)}}
\newcommand{\Di}{D_i}
\newcommand{\Pa}{P_a}
\newcommand{\Pb}{P_b}

\allowdisplaybreaks[4]

\newcommand{\arxiv}[1]{%
  \mbox{[\href{https://arxiv.org/abs/#1}{\textcolor{magenta}{\ttfamily arXiv:#1}}]}}

\DeclareTextCommand{\textunderscore}{OT1}{\leavevmode{\ttfamily\char95}}

\newcommand{\cM}{\check{M}}
\newcommand{\cq}{\check{q}}
\newcommand{\ca}{\check{a}}
\newcommand{\cb}{\check{b}}
\newcommand{\crad}{\check{r}}
\newcommand{\crhs}{\check{\rho}^{2}}
\newcommand{\cDr}{\check{\Delta}_{r}}
\newcommand{\cDth}{\check{\Delta}_{\theta}}
\newcommand{\cXia}{\check{\Xi}_{a}}
\newcommand{\cXib}{\check{\Xi}_{b}}
\newcommand{\clpmu}{\breve{\mu}}
\newcommand{\clpl}{\breve{l}}
\newcommand{\clps}{\breve{s}}
\newcommand{\clpc}{\breve{c}}
\newcommand{\clpr}{\breve{r}}
\newcommand{\clpY}{\breve{Y}}
\newcommand{\clpS}{\breve{S}}
\newcommand{\clpC}{\breve{C}}

\newcommand{\Kv}{K}
\newcommand{\Nmap}{\mathsf{N}}
\newcommand{\Ups}{\Upsilon}
\newcommand{\Uq}{\mathcal{U}}
\newcommand{\Wres}{\mathcal{W}}
\newcommand{\Fr}{\mathcal{F}}

\begin{document}
\global\count\footins=1000\relax

\title{Geodesics of the three-charge rotating AdS black hole%
       \texorpdfstring{\\}{ }in five dimensions in closed form}

\author{\"Ozg\"ur Sar{\i}o\u{g}lu}
\email{sarioglu@metu.edu.tr}
\affiliation{Department of Physics, Faculty of Arts and Sciences,
             Middle East Technical University, 06800, Ankara, Turkey}

\date{December 18, 2026}

\begin{abstract}
The general non-extremal rotating black hole of five-dimensional $U(1)^{3}$
gauged supergravity, with three unequal charges and two unequal rotation
parameters, is
known to have a separable Hamilton--Jacobi equation for null geodesics and,
in a string frame, for massive particles, but its orbits have not been
integrated. We give them in closed form. In every conformal frame the inverse
metric multiplied by the Carter factor is the same tensor, so one pair of
equations covers both cases. In the Mino parameter the radial and the polar
motion decouple, and their polynomials are generically cubics for null
geodesics and quartics for massive particles, whatever the charges. A theorem of Biermann
and Weierstrass gives the radial and polar coordinates about an arbitrary
point of the orbit, and the time coordinate, the two azimuthal angles and the
affine parameter of the string frame follow in terms of the Weierstrass
functions $\wp$,
$\zeta$ and $\sigma$ alone. The time and angular quadratures use the same
charge-dependent radial vector as the radial potential, and at each
nondegenerate horizon the residues are a fixed vector times the superradiance
combination of that horizon. Equal charges return the orbits on the charged rotating
black hole of minimal gauged supergravity through an explicit dictionary,
and switching the charges off returns those on the Kerr--AdS black hole. In
the supersymmetric limit the horizon is degenerate, the resulting double pole
is integrated with the same functions, and the charges, angular momenta, mass
and horizon area agree numerically with those of the known supersymmetric
black holes. For an observer at a finite distance,
the boundary of the shadow is a two-dimensional surface in the three-sphere
of directions, built from a two-parameter family of spherical null orbits.
\end{abstract}

\maketitle

\section{Introduction}\label{sec:intro}

In five dimensions the rotating black hole with a cosmological
constant~\cite{Hawking:1998kw,Gibbons:2004uw} has a Hamilton--Jacobi equation
that separates~\cite{Kunduri:2005fq}. For a negative cosmological constant,
i.e.\ in anti-de~Sitter (AdS) space, its geodesics were integrated case by
case in~\cite{Grunau:2017uzf}, and for either sign of the cosmological
constant they were put into a single closed form
in~\cite{Sarioglu:2026fkx}. The charged rotating AdS black
hole of minimal gauged supergravity~\cite{Chong:2005hr} also has a separable
Hamilton--Jacobi equation and an irreducible Killing
tensor~\cite{Davis:2005ys}, and the orbits of a charged particle on it were
put into the same form in~\cite{Sarioglu:2026zcu}. In both papers the radial and
the polar motion are governed by quartics. A theorem of Biermann and
Weierstrass~\cite{Biermann:1865,WhittakerWatson,Greenhill:1892} solves them
about an arbitrary point of the orbit, and the time coordinate, the azimuthal
angles and the affine parameter then follow by elliptic integrals.

Minimal gauged supergravity is the truncation to equal charges of
five-dimensional $\mathcal{N}=2$ gauged supergravity coupled to two vector
multiplets, i.e.\ of the $U(1)^{3}$ theory~\cite{Cvetic:2004ny}, in which a
black hole carries three independent charges. The general non-extremal
rotating black hole of that theory, with three unequal charges and two
unequal rotation parameters, was found in~\cite{Wu:2011gq}. It contains the
earlier solutions as special cases, i.e.\ the ungauged black holes
of~\cite{Cvetic:1996xz,Cvetic:1996kv}, those with equal rotation parameters
of~\cite{Cvetic:2004ny}, the black hole of~\cite{Chong:2005hr} at equal
charges and that of~\cite{Hawking:1998kw} at zero charge. In four dimensions
the corresponding theory, gauged STU supergravity, admits magnetic as well
as electric charges, and its rotating AdS black holes with four
charges~\cite{Ma:2026osr} and with eight~\cite{Wang:2026xcr} have been
constructed only recently. In five dimensions there is no such doubling. The
three-sphere at infinity has no two-cycle that could carry a magnetic flux,
so a black hole of the $U(1)^{3}$ theory carries no magnetic monopole charge
at infinity.

Much is known about the geodesics of this black hole. In the Einstein frame,
and in the coordinates used here, the Hamilton--Jacobi equation of a massive
particle separates only when the three boost parameters that carry the
charges are equal up to sign or the two rotation parameters are equal up to
sign, and the obstruction lies in a single conformal factor of the
metric~\cite{Davis:2006cs,Chow:2016hdg}. Null geodesics separate
in general, as shown in~\cite{Davis:2006cs} for the ungauged black holes and
in~\cite{Chow:2016hdg} for the solution of~\cite{Wu:2011gq}. The
reason is that the Killing--St\"ackel tensor lives on a conformally related
metric, that of a string frame, and induces only a conformal
Killing--St\"ackel tensor on the Einstein-frame metric~\cite{Chow:2008fe}.
The Killing--St\"ackel tensor of the three-charge solution and its inverse
metric are given in~\cite{Chow:2016hdg}. The massless Klein--Gordon equation
separates on this metric as well~\cite{Birkandan:2014vga}, as it does on the
rotating dyonic AdS black hole of four-dimensional $U(1)^{2}$ gauged
supergravity~\cite{Birkandan:2015yda}. The shadow of such a black hole is
bounded by the rays that approach orbits of constant
radius~\cite{Teo:2003ltt,Cvetic:2017zde}, and for the equal-charge member it
has been drawn for an observer on an axis~\cite{Contreras:2020kgy}. None of
these works integrates the orbits, and in~\cite{Davis:2006cs} the radial
equation is set aside explicitly.

This paper integrates them, for three unequal charges and two unequal
rotation parameters, and three things are reported. The first is the orbits
themselves. In every frame the inverse metric multiplied by one scalar, the
Carter factor, is the same tensor, so the frame enters only through the term
that the mass of the particle multiplies. One pair of equations therefore
covers the two cases treated here, i.e.\ null geodesics, which are the same
curves in every frame, and massive particles in any of the three string
frames, one for each charge. In the
Mino parameter~\cite{Mino:2003yg} the radial and the polar motion decouple.
The leading coefficients of their polynomials are those
of~\cite{Sarioglu:2026fkx,Sarioglu:2026zcu} and carry no charge, so both
polynomials are generically cubics for null geodesics and quartics for
massive particles, and the charges change neither the degrees nor the class of
functions. The radial and polar coordinates, the time coordinate, the two
azimuthal angles and the affine parameter of the string frame follow in
terms of the Weierstrass functions $\wp$, $\zeta$ and $\sigma$ alone. In the
quadratures for the time coordinate and the two azimuthal angles the
charge-dependent terms are contractions of one radial vector, the same that
carries the charges in the radial potential, and at each nondegenerate
horizon their residues are a fixed
vector times the superradiance combination of that horizon.

The second is the set of limits, which is where the result is tested. Equal
charges return the black hole of~\cite{Chong:2005hr} and the orbits
of~\cite{Sarioglu:2026zcu}, through an explicit dictionary in which the rotation
parameters and the radial coordinate of~\cite{Chong:2005hr} are combinations
of those of~\cite{Wu:2011gq} and the charge. Switching off the three boost
parameters that carry the charges, one at a time, ends at the black hole
of~\cite{Hawking:1998kw} and the orbits of~\cite{Sarioglu:2026fkx}. The ungauged limit is the black hole
of~\cite{Cvetic:1996xz} without any change of parameters, whereas equal
rotations reach that of~\cite{Cvetic:2004ny} only through a
reparametrization. In the supersymmetric limit two zeros of the radial
structure function merge, and the resulting double pole is integrated with
the same three functions. We also check numerically that in this limit the
charges, the angular momenta, the mass and the horizon area agree with those
of the supersymmetric black holes of~\cite{Kunduri:2006ek}, a comparison
that~\cite{Lucietti:2023mvj} left open. Since every
result rests on the metric of~\cite{Wu:2011gq}, we have verified
independently that it solves the field equations with three distinct
charges.

The third is the shadow of this black hole. The black hole is
asymptotically AdS, and the observer is kept at a finite
distance~\cite{Grenzebach:2014fha}. In five
dimensions the directions from which the observer receives light form a
three-sphere, and the boundary of the shadow is a two-dimensional surface in
it rather than a curve. We construct that surface from the spherical
orbits, i.e.\ the null orbits of constant radius, and draw two of its
sections in Fig.~\ref{fig:shadow}. As the observer approaches an axis, the
surface tends to a surface of revolution, and at equal charges and for a
distant observer its generating curve is the boundary found
in~\cite{Contreras:2020kgy}, once their radial function is read as in
Sec.~\ref{sec:shadowsurf} and their vertical coordinate is rescaled.

The paper is organized as follows. Section~\ref{sec:metric} records the
solution of~\cite{Wu:2011gq}, inverts its metric, introduces the Einstein
frame and a separable string frame and gives the dictionary
to~\cite{Chong:2005hr} at equal charges. Section~\ref{sec:hj} separates the Hamilton--Jacobi equation.
Section~\ref{sec:firstorder} passes to the Mino parameter and to
dimensionless variables and reads off the degrees of the two polynomials.
Section~\ref{sec:bw} is the solution, taking the radial and polar
coordinates first and then the time coordinate, the two azimuthal angles and
the affine parameter. Section~\ref{sec:limits} works through the limits, and
Sec.~\ref{sec:shadow} finds the spherical orbits and the shadow.
Section~\ref{sec:conclusions} collects the conclusions and the open
questions. It also records what we have checked about the four-charge black
holes found recently in a theory with one more vector
multiplet~\cite{Wu:2026wpa}.

\section{The three-charge solution and its inverse metric}\label{sec:metric}

This section collects the four things the rest of the paper needs: the
solution itself, its inverse metric, the conformal frame in which massive
orbits separate, and the dictionary to the equal-charge case. Conventions
follow~\cite{Sarioglu:2026fkx} and~\cite{Sarioglu:2026zcu}, to which we refer for
anything not repeated here.

\subsection{The solution}\label{sec:solution}

The black hole we study was found in~\cite{Wu:2011gq}. It solves
five-dimensional $\mathcal{N}=2$ gauged supergravity coupled to two vector
multiplets, i.e.\ the $U(1)^3$ theory, whose bosonic Lagrangian is
\begin{equation}\label{eq:lagrangian}
\begin{split}
\mathcal{L}={}&\sqrt{-g}\,\Bigl[\,R+4g^{2}\left(X_{1}+X_{2}+X_{3}\right)
 -3\left(\partial\varphi_{1}\right)^{2}-\left(\partial\varphi_{2}\right)^{2}
 -\tfrac{1}{4}\sum_{i=1}^{3}X_{i}^{2}F_{i}^{2}\,\Bigr]\\
&+\tfrac{1}{4}\,\varepsilon^{\mu\nu\rho\sigma\tau}
  F_{1\mu\nu}F_{2\rho\sigma}A_{3\tau}\,,
\end{split}
\end{equation}
where $F_{i}=\dd A_{i}$, $F_{i}^{2}:=F_{i\mu\nu}F_{i}^{\mu\nu}$,
$\varepsilon^{\mu\nu\rho\sigma\tau}$ is the alternating symbol, with
$\varepsilon^{tr\theta\ph\psi}=-1$ in the coordinates of~\eqref{eq:metric},
and the three scalars
\begin{equation}\label{eq:scalars}
X_{1}=e^{\varphi_{1}+\varphi_{2}}\,,\qquad
X_{2}=e^{\varphi_{1}-\varphi_{2}}\,,\qquad
X_{3}=e^{-2\varphi_{1}}
\end{equation}
obey $X_{1}X_{2}X_{3}=1$. The gauge coupling $g$ sets the cosmological
constant. Throughout this paper we write
\begin{equation}\label{eq:lambdadef}
\lambda:=-g^{2}\,,
\end{equation}
so that every formula of~\cite{Sarioglu:2026fkx,Sarioglu:2026zcu} is inherited
without a change of symbol. The $\lambda$ of~\cite{Sarioglu:2026fkx} carries
either sign. Here $g$ is real and we take $g\neq0$, so $\lambda<0$ and the
solution is asymptotically AdS throughout. The ungauged case $g=0$ is reached
as a limit, in Sec.~\ref{sec:fewer}.

The solution carries a mass parameter $m$, two rotation parameters $a$ and
$b$, and three independent charges encoded in boost parameters
$\delta_{1},\delta_{2},\delta_{3}$. Throughout this paper the indices $i$
and $j$ run over the three charges, i.e.\ over $1,2,3$, and a repeated
index is not summed. We abbreviate
\begin{equation}\label{eq:sc}
s_{i}:=\sinh\delta_{i}\,,\qquad c_{i}:=\cosh\delta_{i}\,,
\end{equation}
and use the structure functions
\begin{equation}\label{eq:structure}
\begin{split}
&\chit:=a^{2}\cos^{2}\theta+b^{2}\sin^{2}\theta\,,\qquad
 \Sig:=r^{2}+\chit\,,\qquad
 H_{i}:=1+\frac{2ms_{i}^{2}}{\Sig}\,,\qquad
 \Xir:=1-\lambda r^{2}\,,\\[2pt]
&R_{1}:=r^{2}+a^{2}\,,\qquad
 R_{2}:=r^{2}+b^{2}\,,\qquad
 \Xia:=1+\lambda a^{2}\,,\qquad
 \Xib:=1+\lambda b^{2}\,,\qquad
 \Dth:=1+\lambda\chit\,.
\end{split}
\end{equation}
The abbreviations $R_{1}$ and $R_{2}$ are those of~\cite{Sarioglu:2026fkx}.
The structure function $\Sig$ coincides in form with the $\rhs$
of~\cite{Sarioglu:2026fkx,Sarioglu:2026zcu}.\footnote{We keep the conventions
of~\cite{Wu:2011gq} for it because in the present paper $\rhs$ is reserved for
the Carter factor, which is not $\Sig$ but a multiple of it, as
Sec.~\ref{sec:frames} makes precise.} We also use the conformal factor and the
charge-dependent combinations
\begin{equation}\label{eq:omegadef}
\Omg:=\left(H_{1}H_{2}H_{3}\right)^{1/3}\,,\qquad
\Xi_{ia}:=1-\lambda a^{2}s_{i}^{2}\,,\qquad
\Xi_{ib}:=1-\lambda b^{2}s_{i}^{2}\,.
\end{equation}
On the solution the scalars of~\eqref{eq:scalars} take the values
$X_{i}=H_{i}/\Omg$, which is the convention of~\cite{Wu:2011gq} and
the reciprocal of the one used in~\cite{Chow:2016hdg}.

The metric is
\begin{equation}\label{eq:metric}
\dd s^{2}=\Omg\,\biggl[-\frac{\Xir\Dth}{\Xia\Xib}\,\dd t^{2}
 +\frac{\Sig\,r^{2}\dd r^{2}}{\Dr}+\frac{\Sig\,\dd\theta^{2}}{\Dth}
 +\frac{R_{1}\sin^{2}\theta}{\Xia}\,\dd\ph^{2}
 +\frac{R_{2}\cos^{2}\theta}{\Xib}\,\dd\psi^{2}
 +\sum_{i=1}^{3}\frac{2ms_{i}^{2}K_{i}^{2}}{\Sig H_{i}\Di}\biggr]\,,
\end{equation}
where
\begin{equation}\label{eq:Di}
\Di:=\prod_{j\neq i}\left(s_{i}^{2}-s_{j}^{2}\right)\,,
\end{equation}
and the three gauge potentials are
\begin{equation}\label{eq:gaugepot}
A_{i}=\frac{2m}{\Sig H_{i}}\,K_{i}\,.
\end{equation}
The one-forms $K_{i}$ of~\eqref{eq:metric} and~\eqref{eq:gaugepot} are
\begin{equation}\label{eq:Ki}
K_{i}=\mathcal{A}_{i}\,\Dth\,\dd t
     +\mathcal{B}_{i}\,\sin^{2}\theta\,\dd\ph
     +\mathcal{C}_{i}\,\cos^{2}\theta\,\dd\psi\,,
\end{equation}
whose coefficients, not to be confused with the potentials $A_{i}$, are
built from the parameters alone and carry no dependence on $r$ or $\theta$,
\begin{equation}\label{eq:ABC}
\begin{split}
\mathcal{A}_{i}&=\frac{1}{\Xia\Xib}\left[
  \frac{s_{i}c_{i}\,\Pa\Pb}{\sqrt{\Xi_{ia}\Xi_{ib}}}
  +\lambda ab\,\frac{SC}{s_{i}c_{i}}\sqrt{\Xi_{ia}\Xi_{ib}}\right]\,,\\[2pt]
\mathcal{B}_{i}&=\frac{1}{\Xia}\left[
  -a\,\frac{s_{i}C}{c_{i}}\,\Pb\sqrt{\frac{\Xi_{ia}}{\Xi_{ib}}}
  +b\,\frac{c_{i}S}{s_{i}}\,\Pa\sqrt{\frac{\Xi_{ib}}{\Xi_{ia}}}\right]\,,\\[2pt]
\mathcal{C}_{i}&=\frac{1}{\Xib}\left[
  -b\,\frac{s_{i}C}{c_{i}}\,\Pa\sqrt{\frac{\Xi_{ib}}{\Xi_{ia}}}
  +a\,\frac{c_{i}S}{s_{i}}\,\Pb\sqrt{\frac{\Xi_{ia}}{\Xi_{ib}}}\right]\,,
\end{split}
\end{equation}
where
\begin{equation}\label{eq:SCPP}
S:=s_{1}s_{2}s_{3}\,,\qquad C:=c_{1}c_{2}c_{3}\,,\qquad
\Pa:=\prod_{j=1}^{3}\sqrt{\Xi_{ja}}\,,\qquad
\Pb:=\prod_{j=1}^{3}\sqrt{\Xi_{jb}}\,.
\end{equation}
In~\eqref{eq:ABC}, $S/s_{i}$ stands for $s_{j}s_{k}$, with $j$ and $k$ the
other two indices, so that the coefficients stay finite as $s_{i}\to0$.
Written this way, $\mathcal{C}_{i}$ is obtained from $\mathcal{B}_{i}$ by
$a\leftrightarrow b$, which together with $\ph\leftrightarrow\psi$ and
$\theta\to\pi/2-\theta$ is a symmetry of the solution.

The radial function is
\begin{equation}\label{eq:Deltar}
\begin{split}
\Dr={}&\left(r^{2}+a^{2}\right)\left(r^{2}+b^{2}\right)\Xir-2mr^{2}\\
&-2m\lambda\Bigl\{\sigma_{1}r^{4}
  -\sigma_{2}\bigl[\left(a^{2}+b^{2}-2m\right)r^{2}
    +a^{2}b^{2}\left(2-\lambda r^{2}\right)\bigr]\\
&\qquad\quad
  +\sigma_{3}\bigl[\left((a+b)^{2}-2m\right)\left((a-b)^{2}-2m\right)
    +2\lambda a^{2}b^{2}\left(2r^{2}+2m+a^{2}+b^{2}\right)
    +\lambda^{2}a^{4}b^{4}\bigr]\\
&\qquad\quad
  -2m\lambda a^{2}b^{2}\left(\sigma_{2}^{2}-4\sigma_{1}\sigma_{3}\right)
 \Bigr\}\,,
\end{split}
\end{equation}
in which
\begin{equation}\label{eq:sigmas}
\sigma_{1}=s_{1}^{2}+s_{2}^{2}+s_{3}^{2}\,,\qquad
\sigma_{2}=s_{1}^{2}s_{2}^{2}+s_{1}^{2}s_{3}^{2}+s_{2}^{2}s_{3}^{2}\,,\qquad
\sigma_{3}=s_{1}^{2}s_{2}^{2}s_{3}^{2}
\end{equation}
are the elementary symmetric functions of
$s_{1}^{2},s_{2}^{2},s_{3}^{2}$. The last line of~\eqref{eq:Deltar} carries
$\sigma_{2}^{2}-4\sigma_{1}\sigma_{3}$ where~\cite{Wu:2011gq} has the equal
$s_{1}^{4}s_{2}^{4}+s_{1}^{4}s_{3}^{4}+s_{2}^{4}s_{3}^{4}-2\sigma_{1}\sigma_{3}$.

Finally, the determinant is
\begin{equation}\label{eq:det}
\sqrt{-g}=\Omg\,\frac{\Sig\,r\sin\theta\cos\theta}{\Xia\Xib}\,,
\end{equation}
and it is by imposing~\eqref{eq:det} that $\Dr$ is fixed
in~\cite{Wu:2011gq}. We rederive~\eqref{eq:det}
in Sec.~\ref{sec:inverse} as a check on~\eqref{eq:metric}.

Two features of~\eqref{eq:metric} drive everything that follows. The
conformal factor $\Omg$ is an overall multiple, so conformally invariant
statements about the bracket are statements about the black hole. Each
$K_{i}$ has components along $\dd t$, $\dd\ph$ and $\dd\psi$ only, so the $r$
and $\theta$ directions never mix with anything.

We have no reason to doubt~\eqref{eq:metric}, but every calculation below
rests on it, so we have verified directly that it solves the field equations
of~\eqref{eq:lagrangian} at three distinct charges and
$\lambda\neq0$.\footnote{Every component of the field equations vanishes in
exact rational arithmetic at two points for each of two independent sets of
parameter values.}

\subsection{The inverse metric}\label{sec:inverse}

Write the bracket of~\eqref{eq:metric} as $\gh$, so that $g=\Omg\,\gh$ and
\begin{equation}\label{eq:brack}
\gh=\gzero+\sum_{i=1}^{3}w_{i}\,K_{i}\otimes K_{i}\,,\qquad
w_{i}:=\frac{2ms_{i}^{2}}{\Sig H_{i}\Di}\,,
\end{equation}
with $\gzero$ the diagonal part, i.e.\ all of~\eqref{eq:metric} apart from
the sum over the three charges. Because every $K_{i}$ is a combination of
$\dd t$,
$\dd\ph$ and $\dd\psi$, the one-forms $\dd r$ and $\dd\theta$ appear
in~\eqref{eq:brack} only through $\gzero$. The bracket is therefore block
diagonal,
\begin{equation}\label{eq:blocks}
\gh_{rr}=\frac{\Sig r^{2}}{\Dr}\,,\qquad
\gh_{\theta\theta}=\frac{\Sig}{\Dth}\,,\qquad
\gh\big|_{\left(t,\ph,\psi\right)}=:B\,,
\end{equation}
and the whole problem is the inversion of the $3\times3$ symmetric matrix
$B$. The radial and polar entries invert on sight,
\begin{equation}\label{eq:rthinv}
g^{rr}=\frac{1}{\Omg}\,\frac{\Dr}{\Sig r^{2}}\,,\qquad
g^{\theta\theta}=\frac{1}{\Omg}\,\frac{\Dth}{\Sig}\,.
\end{equation}

In~\cite{Sarioglu:2026fkx} and~\cite{Sarioglu:2026zcu} the corresponding block was
inverted by a rank-one and then a rank-two update of its diagonal part. Here
the update has rank three, which is the size of the block itself, so the
update formula would only trade the inversion of $B$ for that of another
$3\times3$ matrix. We invert $B$ directly, and the other matrix returns in
Sec.~\ref{sec:hj}.

Its entries are, from~\eqref{eq:brack},
\begin{equation}\label{eq:Bentries}
B_{\mu\nu}=\gzero_{\mu\nu}
          +\sum_{i=1}^{3}w_{i}\left(K_{i}\right)_{\mu}\left(K_{i}\right)_{\nu}
\,,\qquad \mu,\nu\in\left\{t,\ph,\psi\right\}\,,
\end{equation}
with the three diagonal entries $\gzero_{\mu\nu}$ taken from~\eqref{eq:metric}
and the components $\left(K_{i}\right)_{\mu}$ from~\eqref{eq:Ki}. The
determinant is simple even though those entries are not,
\begin{equation}\label{eq:detB}
\det B=-\frac{\sin^{2}\theta\cos^{2}\theta\;\Dth\,\Dr}
             {\Omg^{3}\,\Xia^{2}\,\Xib^{2}}\,,
\end{equation}
the three boosts entering only through the factor
$\Omg^{3}=H_{1}H_{2}H_{3}$ and through $\Dr$. Combining~\eqref{eq:detB}
with~\eqref{eq:blocks},
\begin{equation}\label{eq:detghat}
\det\gh=\gh_{rr}\,\gh_{\theta\theta}\,\det B
       =-\frac{\Sig^{2}r^{2}\sin^{2}\theta\cos^{2}\theta}
               {\Omg^{3}\,\Xia^{2}\,\Xib^{2}}\,,
\end{equation}
and since $g=\Omg\,\gh$ in five dimensions, $\det g=\Omg^{5}\det\gh$, so
that
\begin{equation}\label{eq:detcheck}
\det g=-\,\frac{\Omg^{2}\,\Sig^{2}r^{2}\sin^{2}\theta\cos^{2}\theta}
               {\Xia^{2}\,\Xib^{2}}\,,\qquad
\sqrt{-g}=\Omg\,\frac{\Sig\,r\sin\theta\cos\theta}{\Xia\,\Xib}\,,
\end{equation}
the second of which is the determinant~\eqref{eq:det} promised in
Sec.~\ref{sec:solution}. The $K_{i}$ of~\eqref{eq:Ki} enter $B$
through~\eqref{eq:Bentries} and so enter $\det B$, so~\eqref{eq:detcheck}
tests them and not only the diagonal part.

Cramer's rule now gives the remaining components of the inverse $3\times3$
metric,
\begin{equation}\label{eq:ginvblock}
\Omg\,\det B\begin{pmatrix}
g^{tt} & g^{t\ph} & g^{t\psi}\\
 & g^{\ph\ph} & g^{\ph\psi}\\
 & & g^{\psi\psi}
\end{pmatrix}
=\begin{pmatrix}
B_{\ph\ph}B_{\psi\psi}-B_{\ph\psi}^{2} &
B_{t\psi}B_{\ph\psi}-B_{t\ph}B_{\psi\psi} &
B_{t\ph}B_{\ph\psi}-B_{t\psi}B_{\ph\ph}\\
 & B_{tt}B_{\psi\psi}-B_{t\psi}^{2} &
B_{t\ph}B_{t\psi}-B_{tt}B_{\ph\psi}\\
 & & B_{tt}B_{\ph\ph}-B_{t\ph}^{2}
\end{pmatrix}\,,
\end{equation}
both matrices being symmetric, the lower triangles being left blank. The
right-hand side of~\eqref{eq:ginvblock} is the adjugate of $B$, so that
$\Omg\,\det B$ multiplies the block of $g^{\mu\nu}$ and not that of
$\gh^{\mu\nu}$: the $\left(t,\ph,\psi\right)$ block of $g$ is $\Omg B$, whose
inverse is $B^{-1}/\Omg$. Together with~\eqref{eq:rthinv},
\eqref{eq:Bentries} and~\eqref{eq:detB}, and with every component mixing $r$
or $\theta$ with the other three directions vanishing by~\eqref{eq:blocks},
Eq.~\eqref{eq:ginvblock} determines $g^{\mu\nu}$ completely.

\subsection{The two conformal frames}\label{sec:frames}

The bracket $\gh$ of~\eqref{eq:brack} is common to a whole family of metrics.
Let
\begin{equation}\label{eq:frame}
G:=\Phi\,\gh
\end{equation}
for any positive function $\Phi$ of $r$ and $\theta$. Throughout this paper a
\emph{frame} means a choice of the conformal factor $\Phi$
in~\eqref{eq:frame}, and never a choice of basis or vielbein. Two members of
the family~\eqref{eq:frame} are used. The \emph{Einstein frame} is
$\Phi=\Omg$, in which $G$ is the metric~\eqref{eq:metric} itself and the
field equations take the form~\eqref{eq:lagrangian}. The \emph{string frame}
is $\Phi=H_{3}$, and it is introduced in~\eqref{eq:stringframe} below.
Since $G^{\mu\nu}=\gh^{\mu\nu}/\Phi$, setting
\begin{equation}\label{eq:carter}
\rhs:=\Phi\,\Sig
\end{equation}
gives, in every frame of the family at once,
\begin{equation}\label{eq:spine}
\rhs\,G^{\mu\nu}=\Sig\,\gh^{\mu\nu}\,.
\end{equation}
The right-hand side of~\eqref{eq:spine} carries no $\Phi$. This is the
identity on which the whole paper turns, and it says that the frame enters
the problem through one scalar only, namely the Carter
factor~\eqref{eq:carter}.

Separation of the Hamilton--Jacobi equation needs two things. The first is
that $\Sig\,\gh^{\mu\nu}$ splits into a part depending on $r$ and a part
depending on $\theta$. By~\eqref{eq:spine} that condition is the same in
every frame, and Sec.~\ref{sec:hj} shows it holds. The second applies
only when the orbit is not null. The equation to be separated is the
Hamilton--Jacobi equation
\begin{equation}\label{eq:hjframe}
G^{\mu\nu}\partial_{\mu}S\,\partial_{\nu}S=\eps\,,
\end{equation}
in which $S$ is Hamilton's principal function, as in Eq.~(36)
of~\cite{Sarioglu:2026zcu}, and $\eps=0$ for a massless particle and $\eps=-1$
for a massive one. Multiplying~\eqref{eq:hjframe} by $\rhs$ and
using~\eqref{eq:spine} turns it into
$\Sig\,\gh^{\mu\nu}\partial_{\mu}S\,\partial_{\nu}S=\eps\,\rhs$, so for
$\eps\neq0$ the Carter factor must split as well.
Null orbits are conformally invariant, and for them $\rhs$ drops out, so
$\eps=0$ is settled in every frame of the family by the first condition
alone.

In the Einstein frame $\Phi=\Omg$, and by~\eqref{eq:structure}
and~\eqref{eq:omegadef}
\begin{equation}\label{eq:carterE}
\rho_{\mathrm{E}}^{2}=\Omg\,\Sig
 =\Bigl[\,\prod_{i=1}^{3}\left(\Sig+2ms_{i}^{2}\right)\Bigr]^{1/3}\,,
\end{equation}
a cube root of a cubic in $\Sig$. Unless $s_{1}^{2}=s_{2}^{2}=s_{3}^{2}$ or
$a^{2}=b^{2}$, it is not a sum of a function of $r$ and a function of
$\theta$, so massive orbits do not separate in the Einstein frame in these
coordinates. This obstruction and its two escapes are
known~\cite{Davis:2006cs,Chow:2016hdg}. The escapes are visible
in~\eqref{eq:carterE}. If $s_{1}^{2}$, $s_{2}^{2}$ and $s_{3}^{2}$ share the
value $s^{2}$, the cube root cancels and
$\rho_{\mathrm{E}}^{2}=\Sig+2ms^{2}$, which splits, and that is why the
equal-charge member of the family admits massive orbits in closed
form~\cite{Sarioglu:2026zcu}. If instead $a^{2}=b^{2}$, then $\chit=a^{2}$ and
$\Sig=r^{2}+a^{2}$ carries no $\theta$ at all, so~\eqref{eq:carterE} is a
function of $r$ alone and splits trivially.

When the $s_{i}^{2}$ are not all equal and $a^{2}\neq b^{2}$, neither escape
is open, and one leaves the Einstein frame for the string
frame~\cite{Chow:2008fe}, i.e.\ takes $\Phi=H_{3}$,
\begin{equation}\label{eq:stringframe}
G_{\mathrm{s}}=X_{3}\,g=H_{3}\,\gh\,,
\end{equation}
where the first equality uses $X_{3}=H_{3}/\Omg$ and the subscript marks the
string frame. Its Carter factor is
\begin{equation}\label{eq:carterS}
\rho_{\mathrm{s}}^{2}=H_{3}\,\Sig=\Sig+2ms_{3}^{2}
 =\left(r^{2}+2ms_{3}^{2}\right)+\chit\,,
\end{equation}
which is affine in $\Sig$ and therefore splits for arbitrary charges. The
index $3$ plays no special role: $H_{1}\gh$ and $H_{2}\gh$ serve equally
well, so there are three string frames, one for each charge.

The two conditions have a tensorial reading. When both hold, $G$ carries a
rank-two Killing--St\"ackel tensor, i.e.\ a symmetric $K_{\mu\nu}$ with
$\nabla_{(\mu}K_{\nu\rho)}=0$, and $K^{\mu\nu}p_{\mu}p_{\nu}$ is the
separation constant. When only the first holds, what survives is a
\emph{conformal} Killing--St\"ackel tensor, obeying
$\nabla_{(\mu}Q_{\nu\rho)}=q_{(\mu}g_{\nu\rho)}$, and that separates the null
equation alone. The Einstein frame therefore carries the conformal tensor
and the string frame the Killing one~\cite{Chow:2008fe}. For the present
solution the Killing--St\"ackel tensor is given explicitly
in~\cite{Chow:2016hdg}, and we use the coordinate form throughout.

Both separation conditions are met in the string
frame~\eqref{eq:stringframe}, and $\eps$ may be carried through the whole
calculation as a parameter. We do so from Sec.~\ref{sec:hj} onward.
A reader interested only in massless orbits may set $\eps=0$ throughout and
ignore the choice of frame altogether.

\subsection{The equal-charge limit and the dictionary to CCLP}\label{sec:dict}

Setting $s_{1}=s_{2}=s_{3}=:s$, so that $c_{1}=c_{2}=c_{3}=:c$ as well, must
return the black hole of~\cite{Chong:2005hr}, since at equal charges the
$U(1)^{3}$ theory reduces to minimal gauged
supergravity~\cite{Cvetic:2004ny}. The limit is not, however, taken term by
term. The three $H_{i}$ do coincide, so that $\Omg\to H$ with
$H=1+2ms^{2}/\Sig$, but the denominators $\Di$ of~\eqref{eq:Di} vanish, so
each weight $w_{i}$ of~\eqref{eq:brack} diverges while the three $K_{i}$
become equal. The sum in~\eqref{eq:brack} is a confluent limit. Writing
$v_{i}:=s_{i}^{2}$ and
\begin{equation}\label{eq:confluent}
\sum_{i=1}^{3}w_{i}K_{i}\otimes K_{i}
 =\sum_{i=1}^{3}\frac{F\left(v_{i}\right)}{\prod_{j\neq i}
   \left(v_{i}-v_{j}\right)}\,,\qquad
F\left(v\right):=\frac{2mv}{\Sig+2mv}\,K\left(v\right)\otimes K\left(v\right)\,,
\end{equation}
where $K(v)$ is the $K_{i}$ of~\eqref{eq:Ki} with $s_{i}^{2}$ replaced by
$v$ and with $S$, $C$, $\Pa$ and $\Pb$, which are common to the three terms,
held fixed. The right-hand side is then a second divided difference of $F$,
and as the three $v_{i}$ coincide it tends to
$\tfrac{1}{2}F''\!\left(v\right)$ at $v=s^{2}$, with $S$, $C$, $\Pa$ and
$\Pb$ at their equal-charge values.

Carrying out that limit returns the solution of~\cite{Chong:2005hr} exactly.
We write its parameters and structure functions with a h\'a\v{c}ek, as
$\cM,\cq,\ca,\cb$ and $\crad,\crhs,\cDr,\cDth,\cXia,\cXib$, while
$t,\theta,\ph,\psi$ are shared by the two descriptions and are never marked.
The dictionary is controlled by a single scalar. With
\begin{equation}\label{eq:Ndef}
\Xi_{sa}:=1-\lambda a^{2}s^{2}\,,\qquad
\Xi_{sb}:=1-\lambda b^{2}s^{2}\,,\qquad
\Nmap:=\sqrt{\Xi_{sa}\Xi_{sb}}+\lambda\,abs\,c\,,
\end{equation}
the first two being the $\Xi_{ia},\Xi_{ib}$ of~\eqref{eq:omegadef} at equal
charges, the map reads
\begin{equation}\label{eq:dict}
\begin{split}
\ca&=\frac{ac\sqrt{\Xi_{sb}}-bs\sqrt{\Xi_{sa}}}{\Nmap}\,,\qquad
\cb=\frac{bc\sqrt{\Xi_{sa}}-as\sqrt{\Xi_{sb}}}{\Nmap}\,,\\
\cq&=\frac{2msc\sqrt{\Xi_{sa}\Xi_{sb}}}{\Nmap^{3}}\,,\qquad
\crad^{\,2}=\frac{1}{\Nmap^{2}}
 \left[r^{2}+2ms^{2}-\frac{1-\Nmap^{2}}{\lambda}\right]\,,
\end{split}
\end{equation}
with $t,\theta,\ph$ and $\psi$ unchanged. Four identities make it work,
\begin{equation}\label{eq:dictid}
\cXia=\frac{\Xia}{\Nmap^{2}}\,,\qquad
\cXib=\frac{\Xib}{\Nmap^{2}}\,,\qquad
\crhs=\frac{\Sig+2ms^{2}}{\Nmap^{2}}\,,\qquad
\cDr\!\left(\crad^{\,2}\right)
 =\frac{\Dr\!\left(r^{2}\right)}{\Nmap^{6}\,\crad^{\,2}}\,,
\end{equation}
each written with the h\'a\v{c}ek quantity on the left. The first two give
$\cDth=\Dth/\Nmap^{2}$ and so allow the polar angle to stay fixed while the
rotation parameters change. In the third, the numerator $\Sig+2ms^{2}$ is
the equal-charge Einstein-frame Carter factor $\rho_{\mathrm{E}}^{2}$
of~\eqref{eq:carterE}. The fourth fixes $\cM$, which turns out to be
exactly linear in $m$,
\begin{equation}\label{eq:Mdict}
\cM=\frac{m}{\Nmap^{4}}\Bigl[\left(1+2s^{2}\right)\Xi_{sa}\Xi_{sb}
 -\lambda s^{2}c^{2}\left(a^{2}\Xi_{sb}+b^{2}\Xi_{sa}\right)\Bigr]\,.
\end{equation}
It is symmetric under $a\leftrightarrow b$ and tends to $\left(1+2s^{2}\right)m$
as $\lambda\to0$. It depends on $g$ only through the products $ga$ and $gb$,
and through $\Nmap$ on the sign of $ab$, so that reversing one rotation
changes it.

One feature of~\eqref{eq:dictid} is worth isolating, because the opposite
reading of it is tempting and false. Matching $\crhs$ does not force
$\ca=a$ and $\cb=b$. It pins only the difference,
$\ca^{2}-\cb^{2}=\left(a^{2}-b^{2}\right)/\Nmap^{2}$, and the radial shift
in~\eqref{eq:dict} absorbs everything else. Imposing $\ca=a$ and $\cb=b$
separately is one condition too many, and the resulting system has no
solution, which invites the wrong conclusion that the two black holes are
unrelated.

The consequences are taken up in Sec.~\ref{sec:equalcharge}, where the
orbits of~\cite{Sarioglu:2026zcu} are recovered from those of
Sec.~\ref{sec:bw}.

\section{Separability of the Hamilton--Jacobi equation}\label{sec:hj}

That the Hamilton--Jacobi equation separates on this metric is
known~\cite{Davis:2006cs,Chow:2016hdg}. This section
records the separation in the notation of Sec.~\ref{sec:metric} and in the
form the later sections use. The method is that
of~\cite{Sarioglu:2026fkx,Sarioglu:2026zcu} and is not repeated.

Let $l$ be the parameter along the orbit, proper time when $\eps=-1$ and any
affine parameter when $\eps=0$. The metric~\eqref{eq:metric} and the
potentials~\eqref{eq:gaugepot} are independent of $t$, $\ph$ and $\psi$, so
the three conjugate momenta are constant and the generating function
of~\cite{Sarioglu:2026fkx}, Eq.~(36) of~\cite{Sarioglu:2026zcu}, is inherited
without change,
\begin{equation}\label{eq:Sansatz}
S=-\tfrac{1}{2}\eps\,l-Et+L_{\ph}\ph+L_{\psi}\psi+F\!\left(r,\theta\right)
\,,\qquad
p_{\mu}=\left(-E,\;\partial_{r}F,\;\partial_{\theta}F,\;L_{\ph},\;L_{\psi}
        \right)\,.
\end{equation}
Separation is the statement that $F$ splits as $S_{r}(r)+S_{\theta}(\theta)$.
By~\eqref{eq:hjframe} and~\eqref{eq:spine} what has to split is
\begin{equation}\label{eq:tosplit}
\rhs\left[G^{\mu\nu}p_{\mu}p_{\nu}-\eps\right]
 =\Sig\,\gh^{\mu\nu}p_{\mu}p_{\nu}-\eps\,\rhs=0\,,
\end{equation}
i.e.\ it has to be a function of $r$ plus a function of $\theta$. Its second
term splits in the string frame, by~\eqref{eq:carterS}. Its first term is the
same in every frame, and it splits entry by entry. By~\eqref{eq:rthinv},
$\Sig\,\gh^{rr}=\Dr/r^{2}$ and $\Sig\,\gh^{\theta\theta}=\Dth$. In the
remaining six entries every radial half has $\Dr$ for its only denominator,
while the polar halves are polynomial in $\cos^{2}\theta$ except for the
$1/\Dth$ of the $tt$ entry and the axis factors $1/\sin^{2}\theta$ and
$1/\cos^{2}\theta$ of the $\ph\ph$ and $\psi\psi$ entries, which are already
present in the uncharged case~\cite{Sarioglu:2026fkx}.

The splitting rests on four identities. Three of them carry no charge,
\begin{equation}\label{eq:ids}
\frac{\Sig}{\Xir\Dth}=\frac{r^{2}}{\Xir}+\frac{\chit}{\Dth}\,,
\qquad
\frac{\Sig}{R_{1}\sin^{2}\theta}
 =\frac{1}{\sin^{2}\theta}+\frac{b^{2}-a^{2}}{R_{1}}\,,
\qquad
\frac{\Sig}{R_{2}\cos^{2}\theta}
 =\frac{1}{\cos^{2}\theta}+\frac{a^{2}-b^{2}}{R_{2}}\,,
\end{equation}
and follow from $\Sig=r^{2}\Dth+\chit\Xir$, from
$\Sig=R_{1}+\left(b^{2}-a^{2}\right)\sin^{2}\theta$ and from
$\Sig=R_{2}+\left(a^{2}-b^{2}\right)\cos^{2}\theta$, respectively. The fourth
identity belongs to the charges,
\begin{equation}\label{eq:chargeid}
\delta_{ij}\Di=\mathcal{A}_{i}\mathcal{A}_{j}\Xia\Xib
 +\frac{\mathcal{B}_{i}\mathcal{B}_{j}\Xia
        -\mathcal{C}_{i}\mathcal{C}_{j}\Xib}{b^{2}-a^{2}}\,,
\end{equation}
in which $\Di$ is the product~\eqref{eq:Di} and the coefficients are those
of~\eqref{eq:ABC}. It is~\eqref{eq:chargeid} that confines the three charges
to the radial equation.

Two radial objects carry them there. The first is a triple of scalars, the
rank-three counterpart of the function $\Psi(r)$ of~\cite{Sarioglu:2026fkx},
\begin{equation}\label{eq:Psii}
\Psi_{i}:=\mathcal{A}_{i}\,\frac{\Xia\Xib\,E}{\Xir}
 +\mathcal{B}_{i}\,\frac{\Xia L_{\ph}}{R_{1}}
 +\mathcal{C}_{i}\,\frac{\Xib L_{\psi}}{R_{2}}\,,
\end{equation}
and the second is the symmetric matrix
\begin{equation}\label{eq:Mcal}
\mathcal{M}_{ij}:=\frac{\delta_{ij}\Di}{2ms_{i}^{2}}
 -\lambda\,\frac{\mathcal{A}_{i}\mathcal{A}_{j}\Xia\Xib}{\Xir}
 +\frac{1}{b^{2}-a^{2}}
  \left(\frac{\mathcal{B}_{i}\mathcal{B}_{j}\Xia}{R_{1}}
       -\frac{\mathcal{C}_{i}\mathcal{C}_{j}\Xib}{R_{2}}\right)\,.
\end{equation}
Both are functions of $r$ alone. The matrix that the charge sector actually
produces carries $\theta$ through $\Sig$, $\Dth$, $\sin^{2}\theta$ and
$\cos^{2}\theta$, and~\eqref{eq:chargeid} is the statement that all four
cancel and leave~\eqref{eq:Mcal}.

With~\eqref{eq:ids}--\eqref{eq:Mcal} the two halves of~\eqref{eq:tosplit}
separate. The polar equation is
\begin{equation}\label{eq:thetaeq}
\Dth\left(\frac{\dd S_{\theta}}{\dd\theta}\right)^{\!2}
 -\left(\eps+\frac{\Xia\Xib\,E^{2}}{\Dth}\right)\chit
 +\frac{\Xia L_{\ph}^{2}}{\sin^{2}\theta}
 +\frac{\Xib L_{\psi}^{2}}{\cos^{2}\theta}=K\,,
\end{equation}
and the radial equation is
\begin{equation}\label{eq:req}
\frac{\Dr}{r^{2}}\left(\frac{\dd S_{r}}{\dd r}\right)^{\!2}
 +\widetilde{V}\!\left(r;E,L_{\ph},L_{\psi},\eps\right)=-K\,,
\end{equation}
with
\begin{equation}\label{eq:Vtilde}
\widetilde{V}=-\left(\eps+\frac{\Xia\Xib E^{2}}{\Xir}\right)r^{2}
 -2m\eps s_{3}^{2}
 +\left(b^{2}-a^{2}\right)\left(\frac{\Xia L_{\ph}^{2}}{R_{1}}
  -\frac{\Xib L_{\psi}^{2}}{R_{2}}\right)
 -\sum_{i,j=1}^{3}\left(\mathcal{M}^{-1}\right)_{ij}\Psi_{i}\Psi_{j}\,,
\end{equation}
manifestly a function of $r$ alone. Here $K$ is the constant introduced by
the separation itself, i.e.\ the fifth constant of the motion alongside
$\eps$, $E$, $L_{\ph}$ and $L_{\psi}$. Its value is
fixed only once the terms that belong to neither half have been assigned to
one of them. Ours are fixed by~\eqref{eq:ids}, which puts $\chit/\Dth$ in the
polar half rather than the $\lambda^{-1}\left(1-\Dth^{-1}\right)$ it equals,
and by placing $2m\eps s_{3}^{2}$ in the radial half. Any other assignment
shifts $K$ by a constant, as noted in~\cite{Sarioglu:2026zcu}.

Three things can be read off. The first concerns the coordinates, on which
the second depends. Those of~\cite{Wu:2011gq} are non-rotating at infinity,
\begin{equation}\label{eq:nonrot}
\lim_{r\to\infty}\left(-\frac{g_{t\ph}}{g_{\ph\ph}}\right)
 =\lim_{r\to\infty}\left(-\frac{g_{t\psi}}{g_{\psi\psi}}\right)=0\,,
\end{equation}
whereas in those of~\cite{Sarioglu:2026fkx}, which~\cite{Sarioglu:2026zcu} also
uses, the two limits are $\lambda a$ and $\lambda b$, with $a$ and $b$ the
rotation parameters of the black hole at hand, i.e.\ $\ca$ and $\cb$ of
Sec.~\ref{sec:dict} at equal charges. The two sets are related by Eq.~(15)
of~\cite{Sarioglu:2026zcu}, and the energies conjugate to the two time
translations differ by $\lambda\left(aL_{\ph}+bL_{\psi}\right)$, with the
same reading of $a$ and $b$. The $E$ of~\eqref{eq:thetaeq} is therefore the
co-rotating energy $\Ecal$ of Eq.~(16) there.

The second is that the polar equation~\eqref{eq:thetaeq} contains neither $m$
nor any $s_{i}$. It is Eq.~(28) of~\cite{Sarioglu:2026fkx} with $\Ecal$
written as $E$, i.e.\ the same equation in other coordinates, so the polar
sector of an orbit on the three-charge black hole is that of a geodesic on
the uncharged one. The charges live in~\eqref{eq:Vtilde} alone, in $\Dr$, in
the term $2m\eps s_{3}^{2}$ left by the Carter factor~\eqref{eq:carterS} and
in the last sum.

The third is where the cost of three charges falls.
In~\cite{Sarioglu:2026fkx} the corresponding term is the single square
$V\Psi^{2}$, and in~\cite{Sarioglu:2026zcu} a pair of squares. Here it is a
quadratic form in three scalars, and $\mathcal{M}$ has to be inverted. That
is the one place where the step from one charge to three costs anything. The
determinant is
\begin{equation}\label{eq:detM}
\det\mathcal{M}=\frac{\Dr}{\Xir R_{1}R_{2}}
 \prod_{i=1}^{3}\frac{\Di}{2ms_{i}^{2}}\,,
\end{equation}
and the adjugate of $\mathcal{M}$ is free of $\Dr$. The only additional
candidate radial poles that the last term of~\eqref{eq:Vtilde} brings
therefore occur at zeros of $\Dr$, as
in~\cite{Sarioglu:2026fkx,Sarioglu:2026zcu}, and no new singularity enters
with the second and third charges.

Up to the factor $\Sig$, $\mathcal{M}$ is the other $3\times3$ matrix of
Sec.~\ref{sec:inverse}, the one that the update formula would invert in place
of $B$. By~\eqref{eq:ids} and~\eqref{eq:chargeid},
\begin{equation*}
\frac{\delta_{ij}}{w_{i}}
 +\sum_{\mu}\frac{\left(K_{i}\right)_{\mu}\left(K_{j}\right)_{\mu}}
                 {\gzero_{\mu\mu}}
 =\Sig\,\mathcal{M}_{ij}\,,
\end{equation*}
with $\mu$ running over $t$, $\ph$ and $\psi$. By~\eqref{eq:Bentries}, $B$ is
the diagonal matrix of these $\gzero_{\mu\mu}$ plus
$\sum_{i}w_{i}\,K_{i}\otimes K_{i}$, so the determinant lemma gives
$\det B=\Sig^{3}\det\mathcal{M}\,\prod_{i}w_{i}\prod_{\mu}\gzero_{\mu\mu}$.
With~\eqref{eq:detM} this is~\eqref{eq:detB}.

Equations~\eqref{eq:chargeid}, \eqref{eq:Mcal} and~\eqref{eq:Vtilde} carry
$1/\left(b^{2}-a^{2}\right)$ in denominators, and through $\mathcal{M}^{-1}$
the last one also needs $\Di\neq0$ and $s_{i}\neq0$. They hold as written
for $a^{2}\neq b^{2}$, for three distinct $s_{i}^{2}$ and for nonzero $s_{i}$,
which we assume until Sec.~\ref{sec:limits}. The coincidence limits are
confluent, as in Sec.~\ref{sec:dict}. Those of all three charges and of the
two rotations are taken in Secs.~\ref{sec:equalcharge}
and~\ref{sec:equalrot}, and that of a vanishing $s_{i}$ in
Sec.~\ref{sec:fewer}.

\section{First-order form and the two polynomials}\label{sec:firstorder}

The separated equations of Sec.~\ref{sec:hj} are now turned into the
form the closed-form solution of Sec.~\ref{sec:bw} needs. The route is that
of~\cite{Sarioglu:2026fkx,Sarioglu:2026zcu} and is taken in three steps: raise the
index to get a first-order system, reparametrize it so that the radial and
polar equations decouple, and pass to dimensionless variables, after which
the degrees of the two polynomials can be read off.

\subsection{The Mino parameter}\label{sec:mino}

Raising the index on $p_{\mu}=\partial_{\mu}S$ gives
$\dd x^{\mu}/\dd l=G^{\mu\nu}p_{\nu}$, with $l$ the parameter
of~\eqref{eq:Sansatz} and $G$ the string-frame
metric~\eqref{eq:stringframe}. Each component becomes a first-order
equation, and by~\eqref{eq:spine} every one of them carries the same overall
factor $\rhs$. The radial and polar equations close among themselves,
\begin{equation}\label{eq:drdth}
\rho_{\mathrm{s}}^{2}\,\frac{\dd r}{\dd l}=\pm\sqrt{\Rcal\left(r\right)}\,,
\qquad
\rho_{\mathrm{s}}^{2}\,\frac{\dd\theta}{\dd l}
 =\pm\sqrt{\Tcal\left(\theta\right)}\,,
\end{equation}
the two signs independent of one another and flipping at the turning points,
with
\begin{equation}\label{eq:RTdef}
\begin{split}
\Rcal\left(r\right)&:=\frac{\Dr}{r^{2}}
  \left[\,-K-\widetilde{V}\left(r\right)\right]\,,\\[4pt]
\Tcal\left(\theta\right)&:=\Dth
  \left[K+\eps\,\chit-\frac{\Xia L_{\ph}^{2}}{\sin^{2}\theta}
       -\frac{\Xib L_{\psi}^{2}}{\cos^{2}\theta}\right]
  +\Xia\Xib\,E^{2}\,\chit\,,
\end{split}
\end{equation}
obtained from~\eqref{eq:thetaeq} and~\eqref{eq:req} by solving for
$p_{\theta}^{2}$ and $p_{r}^{2}$. Here $\Tcal$ is that
of~\cite{Sarioglu:2026fkx} unchanged, as it has to be
since~\eqref{eq:thetaeq} is. The radial function $\Rcal$ differs from that
of~\cite{Sarioglu:2026fkx} only through the charges, which enter its prefactor
$\Dr/r^{2}$, the $V-2M$ of~\cite{Sarioglu:2026fkx} at zero charge, the term
$2m\eps s_{3}^{2}$ and the last sum of~\eqref{eq:Vtilde}.

The common factor in~\eqref{eq:drdth} is removed by the Mino parameter
of~\cite{Mino:2003yg},
\begin{equation}\label{eq:mino}
\dd\zeta:=\frac{\dd l}{\rho_{\mathrm{s}}^{2}}
 =\frac{\dd l}{\Sig+2ms_{3}^{2}}\,,
\end{equation}
after which the two decouple,
\begin{equation}\label{eq:minoeqs}
\frac{\dd r}{\dd\zeta}=\pm\sqrt{\Rcal\left(r\right)}\,,
\qquad
\frac{\dd\theta}{\dd\zeta}=\pm\sqrt{\Tcal\left(\theta\right)}\,,
\end{equation}
each in its own variable alone. The remaining three coordinates then follow
by quadrature in $\zeta$.

One difference from~\cite{Sarioglu:2026fkx} and~\cite{Sarioglu:2026zcu} is worth
noting, since it is the only trace the charges leave
on~\eqref{eq:mino}. There the factor removed is $\rhs=r^{2}+\chit$, whereas
here it is the string-frame Carter factor~\eqref{eq:carterS}, larger by the
constant $2ms_{3}^{2}$. That constant changes the relation between $\zeta$
and $l$, and for a massive particle it also reaches $\Rcal$, as the term
$2m\eps s_{3}^{2}$ of~\eqref{eq:Vtilde}. It leaves $\Tcal$ untouched. For
$\eps=0$ the term in $\Rcal$ is absent and the relation between $\zeta$ and
$l$ is immaterial, the orbit being the same curve in every frame
of~\eqref{eq:frame}.

\subsection{Dimensionless form and the degrees}\label{sec:degrees}

The rescaling of~\cite{Sarioglu:2026fkx} carries over, and for once nothing
has to be added to it. Its variables are used below without further comment,
i.e.\ $r=r_{0}\xi$, $a=r_{0}\alpha$, $b=r_{0}\beta$, $t=r_{0}T$,
$l=r_{0}\eta$, $\zeta=\gamma/r_{0}$, $\lambda=\Lambda/r_{0}^{2}$,
$L_{\ph}=r_{0}\ell_{\ph}$, $L_{\psi}=r_{0}\ell_{\psi}$ and
$K=r_{0}^{2}\Kcal$, together with
\begin{equation}\label{eq:r0}
r_{0}:=\sqrt{2m}\,,\qquad x:=\xi^{2}\,,\qquad u:=\cos^{2}\theta\,,
\qquad \delta:=\alpha^{2}-\beta^{2}\,.
\end{equation}
Both $E$ and the $\Psi_{i}$ of~\eqref{eq:Psii} are dimensionless already. So
are the three boost parameters $s_{i}$, which is why the charges need no
rescaled parameter of their own: where~\cite{Sarioglu:2026zcu} had to add
$q=r_{0}^{2}\Qcal$ for its charge, here the three $s_{i}$ serve as they
stand. The system depends on the eleven dimensionless parameters
\begin{equation}\label{eq:params}
\bigl(\alpha,\ \beta,\ \Lambda,\ s_{1},\ s_{2},\ s_{3};\ \
      E,\ \ell_{\ph},\ \ell_{\psi},\ \Kcal,\ \eps\bigr)\,,
\end{equation}
three more than in~\cite{Sarioglu:2026fkx} and one more than
in~\cite{Sarioglu:2026zcu}. Since $2m=r_{0}^{2}$, the mass parameter disappears
from~\eqref{eq:Deltar} altogether, and
$\bar\Delta(x):=\Dr/r_{0}^{4}$ is the cubic obtained
from~\eqref{eq:Deltar} by the substitutions above with $2m\to r_{0}^{2}$.

We follow~\cite{Sarioglu:2026fkx} in writing a bar over the structure
functions of dimension length squared, which acquire one factor of
$r_{0}^{2}$,
\begin{equation}\label{eq:barred}
\bar\chit:=\alpha^{2}\cos^{2}\theta+\beta^{2}\sin^{2}\theta
 =\alpha^{2}u+\beta^{2}\left(1-u\right)\,,\qquad
\bar R_{1}:=x+\alpha^{2}\,,\qquad
\bar R_{2}:=x+\beta^{2}\,,
\end{equation}
while those that are dimensionless keep their form verbatim,
$\Xia=1+\Lambda\alpha^{2}$, $\Xib=1+\Lambda\beta^{2}$, $\Xir=1-\Lambda x$ and
$\Dth=1+\Lambda\bar\chit$. There is accordingly nothing to bar in $\Dth$, and
it appears unbarred below.

Three objects of Sec.~\ref{sec:hj} are of neither kind, and the same
rule bars them by whatever power of $r_{0}$ they carry,
\begin{equation}\label{eq:barred2}
\bar{\mathcal{B}}_{i}:=\frac{\mathcal{B}_{i}}{r_{0}}\,,\qquad
\bar{\mathcal{C}}_{i}:=\frac{\mathcal{C}_{i}}{r_{0}}\,,\qquad
\bar{\mathcal{M}}_{ij}:=r_{0}^{2}\,\mathcal{M}_{ij}\,,
\end{equation}
while $\mathcal{A}_{i}$ carries none and stays as it is. With these, both
the charge identity~\eqref{eq:chargeid} and the scalars~\eqref{eq:Psii} keep
their form verbatim. The pair~\eqref{eq:minoeqs} becomes
\begin{equation}\label{eq:PQode}
\left(\frac{\dd x}{\dd\gamma}\right)^{\!2}=4\,P\left(x\right)\,,
\qquad
\left(\frac{\dd u}{\dd\gamma}\right)^{\!2}=4\,Q\left(u\right)\,,
\end{equation}
with
\begin{align}
P\left(x\right)&=\bar\Delta\left(x\right)
 \left[\,\eps\left(x+s_{3}^{2}\right)-\Kcal
  +\frac{\Xia\Xib E^{2}x}{\Xir}
  +\frac{\delta\Xia\ell_{\ph}^{2}}{\bar R_{1}}
  -\frac{\delta\Xib\ell_{\psi}^{2}}{\bar R_{2}}
  +\sum_{i,j=1}^{3}\bigl(\bar{\mathcal{M}}^{-1}\bigr)_{ij}\Psi_{i}\Psi_{j}
 \right]\,,\label{eq:Pdef}\\
Q\left(u\right)&=\Dth
 \Bigl[\left(\Kcal+\eps\,\bar\chit\right)u\left(1-u\right)
  -\Xia\ell_{\ph}^{2}\,u-\Xib\ell_{\psi}^{2}\left(1-u\right)\Bigr]
 +\Xia\Xib\,E^{2}\,\bar\chit\,u\left(1-u\right)\,.\label{eq:Qdef}
\end{align}
That $Q$ is a polynomial is manifest, and it is Eq.~(64)
of~\cite{Sarioglu:2026fkx} with $\Ecal$ written as $E$, since the polar
equation~\eqref{eq:thetaeq} is that of~\cite{Sarioglu:2026fkx}. That $P$ is
one is not manifest, since $\Xir$, $\bar R_{1}$, $\bar R_{2}$ and
$\bar\Delta$ appear in denominators in~\eqref{eq:Pdef}. The last enters
through the final sum alone, by way of the determinant~\eqref{eq:detM}, and
the prefactor in~\eqref{eq:Pdef} removes it. The other three cancel against
the same sum, exactly as they cancel against the poles of $\Psi^{2}$
in~\cite{Sarioglu:2026fkx}.

We write $p_{k}$ and $q_{k}$ for the coefficients of the two polynomials,
\begin{equation}\label{eq:pqcoef}
P\left(x\right)=\sum_{k=0}^{4}p_{k}x^{k}\,,\qquad
Q\left(u\right)=\sum_{k=0}^{4}q_{k}u^{k}\,,
\end{equation}
as in~\cite{Sarioglu:2026fkx,Sarioglu:2026zcu}. Both are generically
\emph{quartic}, and
their leading coefficients are those of~\cite{Sarioglu:2026zcu},
\begin{equation}\label{eq:leading}
p_{4}=-\Lambda\eps\,,\qquad q_{4}=-\Lambda\delta^{2}\eps\,,
\end{equation}
so that each is at most a \emph{cubic} when $\eps=0$. Their cubic
coefficients are then $p_{3}=\Xia\Xib E^{2}+\Lambda\Kcal$ and
$q_{3}=-\delta p_{3}$, so the two drop to quadratics together when
$\Xia\Xib E^{2}+\Lambda\Kcal=0$, which is possible for $\Lambda\neq0$. A
massless particle therefore generically moves on a pair of cubics, and its
orbit is the same in every frame of~\eqref{eq:frame}. For $\Lambda\neq0$ a
massive one generically moves on a pair of quartics. Unless
$s_{1}^{2}=s_{2}^{2}=s_{3}^{2}$ or $a^{2}=b^{2}$, these are not available in
the Einstein frame, by the discussion after~\eqref{eq:carterE}, but they are
in each string frame~\eqref{eq:stringframe}.
Section~\ref{sec:bw} inverts a quartic and reaches the cubic as the case in
which the leading coefficient vanishes, so the two are never treated
separately and $\eps$ is carried to the end.

\section{Closed-form solution in terms of Weierstrass functions}\label{sec:bw}

This section integrates~\eqref{eq:PQode} and then the three remaining
coordinates. The first half, the solution for $x$ and $u$, carries over
from~\cite{Sarioglu:2026fkx}. Section~V
of~\cite{Sarioglu:2026fkx} solves a pair of equations of that form using
nothing about $P$ and $Q$ beyond their being quartics with real coefficients,
so Secs.~\ref{sec:bwthm}--\ref{sec:polarsol} record only where the three
charges enter. The second half is new, since the quadratures for $T$, $\ph$
and $\psi$ have not been written down for this black hole.
Sections~\ref{sec:timesol} and~\ref{sec:affine} assemble them. Throughout,
$\gamma$ is the dimensionless Mino parameter of~\eqref{eq:PQode},
$\gamma_{0}$ is its value at the point where the orbit is started, and
$z:=\gamma-\gamma_{0}$.

\subsection{The theorem and the invariants}\label{sec:bwthm}

Both equations of~\eqref{eq:PQode} are of the form
\begin{equation}\label{eq:bwform}
\left(\frac{\dd y}{\dd z}\right)^{\!2}=f\left(y\right)\,,
\qquad y\left(0\right)=y_{0}\,,
\end{equation}
with $f$ a quartic, namely $y=x$ and $f=4P$ in the radial sector and $y=u$
and $f=4Q$ in the polar one. Writing
$f(y)=a_{0}y^{4}+4a_{1}y^{3}+6a_{2}y^{2}+4a_{3}y+a_{4}$ and setting
\begin{equation}\label{eq:g2g3}
g_{2}:=a_{0}a_{4}-4a_{1}a_{3}+3a_{2}^{2}\,,\qquad
g_{3}:=a_{0}a_{2}a_{4}+2a_{1}a_{2}a_{3}-a_{2}^{3}-a_{0}a_{3}^{2}
       -a_{1}^{2}a_{4}\,,
\end{equation}
the theorem of Biermann and
Weierstrass~\cite{Biermann:1865,WhittakerWatson,Greenhill:1892}, in the form
quoted as Eq.~(75) of~\cite{Sarioglu:2026fkx}, gives
\begin{equation}\label{eq:bw}
y\left(z\right)=y_{0}
 +\frac{-\,s\,\wp'\left(z\right)
        +\dfrac{1}{2}f'\left(y_{0}\right)
         \left[\,\wp\left(z\right)
                 -\dfrac{1}{24}f''\left(y_{0}\right)\,\right]
        +\dfrac{1}{24}f\left(y_{0}\right)f'''\left(y_{0}\right)}
       {2\left[\,\wp\left(z\right)
                 -\dfrac{1}{24}f''\left(y_{0}\right)\,\right]^{2}
        -\dfrac{1}{48}f\left(y_{0}\right)f^{(4)}\left(y_{0}\right)}\,,
\end{equation}
where $\wp(z):=\wp(z;g_{2},g_{3})$ and $s$ is either square root of
$f(y_{0})$. Three properties of~\eqref{eq:bw} are what make it the right
tool here, and all three are discussed in Sec.~V\,A
of~\cite{Sarioglu:2026fkx}. The starting point $y_{0}$ is an arbitrary point
of the orbit and need not be a zero of $f$, the right-hand side is manifestly
real whatever the root structure of $f$, and neither~\eqref{eq:g2g3}
nor~\eqref{eq:bw} divides by $a_{0}$.

Matching $4P$ against the normalization above gives $a_{0}=4p_{4}$,
$a_{1}=p_{3}$, $a_{2}=2p_{2}/3$, $a_{3}=p_{1}$ and $a_{4}=4p_{0}$, whence
the radial invariants
\begin{equation}\label{eq:ginv}
\begin{split}
g_{2}^{(r)}&=\frac{4}{3}\,\mathcal{I}\left[P\right]\,,\qquad\qquad
g_{3}^{(r)}=\frac{4}{27}\,\mathcal{J}\left[P\right]\,,\\[4pt]
\mathcal{I}\left[P\right]&:=p_{2}^{2}-3p_{1}p_{3}+12p_{0}p_{4}\,,\\[2pt]
\mathcal{J}\left[P\right]&:=72p_{0}p_{2}p_{4}+9p_{1}p_{2}p_{3}
 -27p_{1}^{2}p_{4}-27p_{0}p_{3}^{2}-2p_{2}^{3}\,,
\end{split}
\end{equation}
and $g_{2}^{(\theta)}$, $g_{3}^{(\theta)}$ by the same expressions with the
$q_{k}$. The three charges reach the radial invariants through the
coefficients of~\eqref{eq:Pdef} and the polar ones not at all.

\subsection{The radial solution}\label{sec:radialsol}

Taking $y=x$ and $f=4P$ in~\eqref{eq:bwform}--\eqref{eq:bw}, and abbreviating
$\wp_{\!*}^{(r)}(z):=\wp\bigl(z;g_{2}^{(r)},g_{3}^{(r)}\bigr)-P''(x_{0})/6$,
\begin{equation}\label{eq:xsol}
x\left(\gamma\right)=x_{0}
 +\frac{P'\left(x_{0}\right)\wp_{\!*}^{(r)}\left(z\right)
        -s_{r}\sqrt{P\left(x_{0}\right)}\,
         \wp'\bigl(z;g_{2}^{(r)},g_{3}^{(r)}\bigr)
        +2P\left(x_{0}\right)\left(p_{3}+4p_{4}x_{0}\right)}
       {\bigl[\wp_{\!*}^{(r)}\left(z\right)\bigr]^{2}
        -4p_{4}P\left(x_{0}\right)}\,,
\end{equation}
with $s_{r}=\pm1$ the sign of $\dd x/\dd\gamma$ at $\gamma_{0}$, and
$r(\gamma)=r_{0}\sqrt{x(\gamma)}$ wherever $x\geq0$. Equation~\eqref{eq:xsol} is Eq.~(81)
of~\cite{Sarioglu:2026fkx} with the coefficients of~\eqref{eq:Pdef} in place
of its own, and everything said about that equation in its Sec.~V\,B holds
unaltered. In particular $x(\gamma)$ is an elliptic function of the Mino
parameter, and nothing in~\eqref{eq:xsol} degenerates when $p_{4}$ vanishes,
which by~\eqref{eq:leading} is the massless case. If the starting point is a
radial turning point the square root and the last term of the numerator both
drop out, leaving $x=x_{0}+P'(x_{0})/\wp_{\!*}^{(r)}(z)$. The starting
point $x_{0}$ is any point of the orbit, so no turning point has to be
located first, although on the AdS black hole the real solution always moves
on an interval that ends at a zero of $P$, possibly inside a horizon or at
negative $x$.

\subsection{The polar solution}\label{sec:polarsol}

None of the three charges appears in the polar sector. The polar
equation~\eqref{eq:thetaeq} carries no $m$ and no $s_{i}$, its polynomial $Q$
is~\eqref{eq:Qdef}, and $u(\gamma)$ follows from~\eqref{eq:bw} with $y=u$ and
$f=4Q$, after which $\theta=\arccos\sqrt{u}$. The endpoint values are
\begin{equation}\label{eq:Qends}
Q\left(0\right)=-\,\Xib^{2}\ell_{\psi}^{2}\,,\qquad
Q\left(1\right)=-\,\Xia^{2}\ell_{\ph}^{2}\,,
\end{equation}
so each rotation plane presents a centrifugal barrier at its own axis unless
the corresponding angular momentum vanishes, $u$ ranges over a band bounded
by zeros of $Q$ and oscillates between them when both are simple, and the
polar quartic degenerates to a quadratic when $\alpha^{2}=\beta^{2}$. A particle on the
three-charge black hole therefore has the same polar motion as one on the
uncharged black hole with the same $E$, $\Kcal$, $\ell_{\ph}$ and $\ell_{\psi}$.

\subsection{The time coordinate and the azimuthal angles}\label{sec:timesol}

With $x(\gamma)$ and $u(\gamma)$ in hand the three cyclic coordinates follow
by quadrature. In first-order form a geodesic of $G$ obeys
$\dd x^{\mu}/\dd l=G^{\mu\nu}p_{\nu}$. Multiplying by the Carter
factor~\eqref{eq:carter} and using~\eqref{eq:spine} turns this into
\begin{equation}\label{eq:quadstart}
\frac{\dd x^{\mu}}{\dd\zeta}=\rhs\,G^{\mu\nu}p_{\nu}
 =\Sig\,\gh^{\mu\nu}p_{\nu}\,,
\end{equation}
in which the conformal factor has canceled. As functions of $x$ and $u$,
the three quadratures are therefore the same in every frame of the
family~\eqref{eq:frame}. For a massive particle the frame still enters
through $x(\gamma)$.

The right-hand side of~\eqref{eq:quadstart} was taken apart in
Sec.~\ref{sec:inverse}, and its pieces are already of the shape this section
needs. The seed $\gzero$ is diagonal, so inverting it and contracting with
the three constant momenta costs nothing and leaves one quantity for each of
$t$, $\ph$ and $\psi$,
\begin{equation}\label{eq:seedpieces}
\frac{\Xia\Xib E}{\Xir\Dth}\,,\qquad
\frac{\Xia\ell_{\ph}}{\bar R_{1}\sin^{2}\theta}\,,\qquad
\frac{\Xib\ell_{\psi}}{\bar R_{2}\cos^{2}\theta}\,,
\end{equation}
each a function of $r$ times a function of $\theta$. Contracting the same
inverse seed with the three one-forms $\Kv_{i}$ instead leaves
$-\Xia\Xib\mathcal{A}_{i}/\Xir$, $\Xia\bar{\mathcal{B}}_{i}/\bar R_{1}$ and
$\Xib\bar{\mathcal{C}}_{i}/\bar R_{2}$, which carry no $\theta$ at all.
Contracting the $\Kv_{i}$ with~\eqref{eq:seedpieces}, their $\Dth$,
$\sin^{2}\theta$ and $\cos^{2}\theta$ canceling those
of~\eqref{eq:seedpieces}, returns $\Psi_{i}$, the triple of radial scalars
already defined in~\eqref{eq:Psii}. The rank-three update of
Sec.~\ref{sec:inverse} therefore introduces nothing new here. Setting
\begin{equation}\label{eq:Ups}
\Ups_{i}:=\sum_{j=1}^{3}\bigl(\bar{\mathcal{M}}^{-1}\bigr)_{ij}\Psi_{j}\,,
\end{equation}
which is radial because $\bar{\mathcal{M}}$ and $\Psi_{j}$ both are, and
applying the three charge-free identities of~\eqref{eq:ids}, the quadratures
read
\begin{equation}\label{eq:quad}
\begin{split}
\frac{\dd T}{\dd\gamma}&=\Xia\Xib E
 \left[\frac{x}{\Xir}+\frac{\bar\chit}{\Dth}\right]
 +\frac{\Xia\Xib}{\Xir}\sum_{i=1}^{3}\mathcal{A}_{i}\Ups_{i}\,,\\[4pt]
\frac{\dd\ph}{\dd\gamma}&=\Xia\ell_{\ph}
 \left[\frac{1}{\sin^{2}\theta}-\frac{\delta}{\bar R_{1}}\right]
 -\frac{\Xia}{\bar R_{1}}\sum_{i=1}^{3}\bar{\mathcal{B}}_{i}\Ups_{i}\,,\\[4pt]
\frac{\dd\psi}{\dd\gamma}&=\Xib\ell_{\psi}
 \left[\frac{1}{\cos^{2}\theta}+\frac{\delta}{\bar R_{2}}\right]
 -\frac{\Xib}{\bar R_{2}}\sum_{i=1}^{3}\bar{\mathcal{C}}_{i}\Ups_{i}\,.
\end{split}
\end{equation}
The charge-dependent terms of~\eqref{eq:quad} are contractions of $\Ups_{i}$
with the coefficients~\eqref{eq:ABC} and~\eqref{eq:barred2}, and $\Ups_{i}$
is not a new object. By its definition~\eqref{eq:Ups},
\begin{equation}\label{eq:UpsPsi}
\sum_{i=1}^{3}\Psi_{i}\Ups_{i}
 =\sum_{i,j=1}^{3}\bigl(\bar{\mathcal{M}}^{-1}\bigr)_{ij}\Psi_{i}\Psi_{j}\,,
\end{equation}
and the right-hand side is the last term of the bracket
in~\eqref{eq:Pdef}, where it arrived from the radial
potential~\eqref{eq:Vtilde}. One inversion of $\bar{\mathcal{M}}$ therefore
settles the radial equation and all three quadratures together. The polar
part of each line of~\eqref{eq:quad} carries a single pole, at $\Dth=0$ for
$T$ and at the respective axis for each angle, because the coordinates
of~\cite{Wu:2011gq} do not rotate at infinity.

Let $\Uq_{T}$, $\Uq_{\ph}$ and $\Uq_{\psi}$ denote $\bar\Delta$ times the
radial part of the corresponding line of~\eqref{eq:quad}, i.e.\ times that
line with its one polar term removed. That the three are polynomials is not
obvious. Each radial part carries poles at $\Xir=0$, at $\bar R_{1}=0$ and
at $\bar R_{2}=0$, and for generic parameters none of them is a zero of
$\bar\Delta$. All three cancel
against the $\Ups_{i}$, exactly as the same three cancel against the poles
of $\Psi^{2}$ in~\cite{Sarioglu:2026fkx} and out of the bracket
of~\eqref{eq:Pdef}. What survives is polynomial: $\Uq_{T}$ is a cubic with
leading coefficient $\Xia\Xib E$, while $\Uq_{\ph}$ and $\Uq_{\psi}$ are
quadratics. The only poles of~\eqref{eq:quad} in $x$ are therefore the zeros
of $\bar\Delta$, the positive ones among which locate the horizons.

Write $x_{1}$, $x_{2}$, $x_{3}$ for those zeros, so that
$\bar\Delta(x)=-\Lambda(x-x_{1})(x-x_{2})(x-x_{3})$, and take them simple,
which they are for generic values of~\eqref{eq:params}. Since
$\Uq_{\ph}$ and $\Uq_{\psi}$ are of lower degree than $\bar\Delta$, the two
azimuthal radial parts are pure partial fractions. The time one leaves a
constant,
\begin{equation}\label{eq:pf}
\frac{\Uq_{T}\left(x\right)}{\bar\Delta\left(x\right)}
 =-\frac{\Xia\Xib E}{\Lambda}
  +\sum_{h=1}^{3}\frac{\Wres_{h}}{x-x_{h}}\,,
\qquad
\Wres_{h}:=\frac{\Uq_{T}\left(x_{h}\right)}{\bar\Delta'\left(x_{h}\right)}\,,
\end{equation}
and that constant is canceled by the one the polar part delivers, because
$\bar\chit/\Dth=(1-1/\Dth)/\Lambda$. When the zeros of $\bar\Delta$ are
simple, only simple poles survive, in $x$ and in $u$ alike, so the
quadratures are elliptic integrals of the third kind alone whenever
$\Lambda\neq0$ and the lattices are nondegenerate. With simple poles only, the second kind would
need the quadrature of $x$ or of $u$ itself, and the argument of Sec.~V\,D
of~\cite{Sarioglu:2026fkx}, through its Eq.~(99), shows that
$\int x\,\dd\gamma$ is of the second kind when $p_{4}=0$, for a cubic $P$
with a nondegenerate lattice. Since
$p_{4}=-\Lambda\eps$ by~\eqref{eq:leading}, no charge can change that. In
$T$ these quadratures appear only in the ungauged limit of
Sec.~\ref{sec:fewer}, where $\bar\Delta$ drops to a quadratic and the time
equation acquires a polynomial part. The affine parameter of
Sec.~\ref{sec:affine} is built from them, and there the second kind arises
for null orbits as well. Two of the $x_{h}$ coincide whenever the horizon is
degenerate, and that case, where a double pole brings in the second kind, is
taken up in Sec.~\ref{sec:bps}.

The residues of the two azimuthal quadratures are not independent of
$\Wres_{h}$, and the reason is~\eqref{eq:detM}. The determinant there
carries $\Dr$ as a factor, and $\bar{\mathcal{M}}$ is a constant multiple of
$\mathcal{M}$, so where its entries are finite, $\bar{\mathcal{M}}$ is
singular exactly at the zeros of $\bar\Delta$. At a simple zero at which
$\bar{\mathcal{M}}$ is finite it has rank two, since a lower rank would make
that zero of the determinant at least double, and the adjugate of a
$3\times3$ matrix of rank two has rank one. Writing
$\operatorname{adj}\bar{\mathcal{M}}=v\,w^{\mathsf{T}}$ there and using
$\bar{\mathcal{M}}^{-1}=\operatorname{adj}\bar{\mathcal{M}}/
\det\bar{\mathcal{M}}$, the residue of the vector~\eqref{eq:Ups} at $x_{h}$
is proportional to $v_{i}\,(w\cdot\Psi)$. Every residue is therefore a
fixed vector contracted with one and the same scalar, and the constants of
motion enter all three only through that scalar. Setting
\begin{equation}\label{eq:Omres}
\Omega_{\ph}\left(x_{h}\right):=-\frac{\Xir}{\Xib\bar R_{1}}\,
 \frac{\sum_{i=1}^{3}\bar{\mathcal{B}}_{i}v_{i}}
      {\sum_{i=1}^{3}\mathcal{A}_{i}v_{i}}\,,
\qquad
\Omega_{\psi}\left(x_{h}\right):=-\frac{\Xir}{\Xia\bar R_{2}}\,
 \frac{\sum_{i=1}^{3}\bar{\mathcal{C}}_{i}v_{i}}
      {\sum_{i=1}^{3}\mathcal{A}_{i}v_{i}}\,,
\end{equation}
with every quantity on the right evaluated at $x_{h}$, the azimuthal residues
are $\Omega_{\ph}(x_{h})\Wres_{h}$ and $\Omega_{\psi}(x_{h})\Wres_{h}$.
Neither ratio depends on the normalization of $v$, and both are defined only
at the zeros of $\bar\Delta$, where the rank drops. Should
$\sum_{i}\mathcal{A}_{i}v_{i}$ vanish at some $x_{h}$, or
$\bar{\mathcal{M}}$ fail to be finite there, as at $x=0$ in
Sec.~\ref{sec:fewer}, the azimuthal residues there are used as they stand,
i.e.\ $\Uq_{\ph}(x_{h})/\bar\Delta'(x_{h})$ and
$\Uq_{\psi}(x_{h})/\bar\Delta'(x_{h})$, in place of
$\Omega_{\ph}(x_{h})\Wres_{h}$ and $\Omega_{\psi}(x_{h})\Wres_{h}$
in~\eqref{eq:final} and~\eqref{eq:solution}. At a horizon the ratios are the
angular velocities of its Killing generator with respect to $T$, i.e.\
$\partial_{T}+\Omega_{\ph}\partial_{\ph}+\Omega_{\psi}\partial_{\psi}$ is null
there, so that those with respect to $t$ are $\Omega_{\ph}/r_{0}$ and
$\Omega_{\psi}/r_{0}$. They carry the parameters of the black hole and $x_{h}$
alone. At a zero of $\bar\Delta$ that is not a horizon they are ratios of
residues and nothing more. The
scalar $w\cdot\Psi$ is proportional to
\begin{equation}\label{eq:superrad}
E-\Omega_{\ph}\left(x_{h}\right)\ell_{\ph}
 -\Omega_{\psi}\left(x_{h}\right)\ell_{\psi}\,,
\end{equation}
which is the superradiance combination for the horizon in question. A
particle sitting at the superradiant threshold of a given simple horizon therefore
receives no contribution at all from that zero, in $T$ and in both angles at
once. The residue ratios are Eq.~(113) of~\cite{Sarioglu:2026fkx}, and the
single combination~\eqref{eq:superrad} is Eq.~(74) of~\cite{Sarioglu:2026zcu},
with a further term $e\Phi$ there for the charged particle. Here both follow from the rank of an
adjugate rather than from an explicit factorization.

Collecting the poles, with $\Dth=\delta\Lambda\left(u-u_{\Lambda}\right)$,
$u_{\Lambda}:=-\Xib/(\Lambda\delta)$ and
$c_{\theta}:=\Xia\Xib E/(\Lambda\delta)$,
\begin{equation}\label{eq:final}
\begin{split}
\frac{\dd T}{\dd\gamma}&=\sum_{h=1}^{3}\frac{\Wres_{h}}{x-x_{h}}
 -\frac{c_{\theta}}{\Lambda}\,\frac{1}{u-u_{\Lambda}}\,,\\[4pt]
\frac{\dd\ph}{\dd\gamma}&=\sum_{h=1}^{3}
 \frac{\Omega_{\ph}\left(x_{h}\right)\Wres_{h}}{x-x_{h}}
 -\frac{\Xia\ell_{\ph}}{u-1}\,,\\[4pt]
\frac{\dd\psi}{\dd\gamma}&=\sum_{h=1}^{3}
 \frac{\Omega_{\psi}\left(x_{h}\right)\Wres_{h}}{x-x_{h}}
 +\frac{\Xib\ell_{\psi}}{u}\,.
\end{split}
\end{equation}
Integrating a simple pole along the orbit is done once and for all in
Sec.~V\,D of~\cite{Sarioglu:2026fkx}. Let $\zeta_{\mathrm{w}}$ and $\sigma$
be the Weierstrass functions of the lattice at hand, normalized by
$\zeta_{\mathrm{w}}'=-\wp$ and $\sigma'/\sigma=\zeta_{\mathrm{w}}$, the
subscript distinguishing the first from the Mino parameter
of~\eqref{eq:mino}, and let
\begin{equation}\label{eq:third}
\Pi\left(z;v\right):=\frac{1}{\wp'\left(v\right)}
 \left[\,2z\,\zeta_{\mathrm{w}}\left(v\right)
         +\ln\frac{\sigma\left(v-z\right)}{\sigma\left(v+z\right)}\,\right]
\end{equation}
be the elliptic integral of the third kind in Weierstrass form, so that
$\partial\Pi/\partial z=1/[\wp(z)-\wp(v)]$. With $x_{R}$ a simple zero of
$P$ that $x(\gamma)$ reaches and $u_{R}$ one of $Q$ that $u(\gamma)$ reaches,
the two primitives
\begin{equation}\label{eq:AA}
\begin{split}
\Fr_{r}\left(x_{*};z\right)&:=\frac{z}{x_{R}-x_{*}}
 -\frac{P'\left(x_{R}\right)}{\left(x_{R}-x_{*}\right)^{2}}\,
  \Pi^{(r)}\left(z;v_{*}\right)\,,\qquad
\wp^{(r)}\left(v_{*}\right)=\frac{P''\left(x_{R}\right)}{6}
 -\frac{P'\left(x_{R}\right)}{x_{R}-x_{*}}\,,\\[4pt]
\Fr_{\theta}\left(u_{*};z\right)&:=\frac{z}{u_{R}-u_{*}}
 -\frac{Q'\left(u_{R}\right)}{\left(u_{R}-u_{*}\right)^{2}}\,
  \Pi^{(\theta)}\left(z;w_{*}\right)\,,\qquad
\wp^{(\theta)}\left(w_{*}\right)=\frac{Q''\left(u_{R}\right)}{6}
 -\frac{Q'\left(u_{R}\right)}{u_{R}-u_{*}}\,,
\end{split}
\end{equation}
built from the invariants~\eqref{eq:ginv} of the respective sectors, satisfy
$\dd\Fr_{r}/\dd\gamma=1/(x-x_{*})$ and
$\dd\Fr_{\theta}/\dd\gamma=1/(u-u_{*})$. Writing
$[\,g\,]_{\gamma_{0}}^{\gamma}:=g(\gamma)-g(\gamma_{0})$, and letting $z_{r}$
and $z_{\theta}$ be measured from the Mino times at which $x_{R}$ and $u_{R}$
are attained, and continuing the logarithm of~\eqref{eq:third} along the
orbit as in Sec.~V\,D of~\cite{Sarioglu:2026fkx}, \eqref{eq:final}
integrates to
\begin{equation}\label{eq:solution}
\begin{split}
T\left(\gamma\right)&=T\left(\gamma_{0}\right)
 +\sum_{h=1}^{3}\Wres_{h}
  \Bigl[\,\Fr_{r}\left(x_{h};z_{r}\right)\,\Bigr]_{\gamma_{0}}^{\gamma}
 -\frac{c_{\theta}}{\Lambda}
  \Bigl[\,\Fr_{\theta}\left(u_{\Lambda};z_{\theta}\right)
  \,\Bigr]_{\gamma_{0}}^{\gamma}\,,\\[4pt]
\ph\left(\gamma\right)&=\ph\left(\gamma_{0}\right)
 +\sum_{h=1}^{3}\Omega_{\ph}\left(x_{h}\right)\Wres_{h}
  \Bigl[\,\Fr_{r}\left(x_{h};z_{r}\right)\,\Bigr]_{\gamma_{0}}^{\gamma}
 -\Xia\ell_{\ph}
  \Bigl[\,\Fr_{\theta}\left(1;z_{\theta}\right)
  \,\Bigr]_{\gamma_{0}}^{\gamma}\,,\\[4pt]
\psi\left(\gamma\right)&=\psi\left(\gamma_{0}\right)
 +\sum_{h=1}^{3}\Omega_{\psi}\left(x_{h}\right)\Wres_{h}
  \Bigl[\,\Fr_{r}\left(x_{h};z_{r}\right)\,\Bigr]_{\gamma_{0}}^{\gamma}
 +\Xib\ell_{\psi}
  \Bigl[\,\Fr_{\theta}\left(0;z_{\theta}\right)
  \,\Bigr]_{\gamma_{0}}^{\gamma}\,,
\end{split}
\end{equation}
which with~\eqref{eq:xsol} and the polar solution of
Sec.~\ref{sec:polarsol} completes the integration.

Three cases need a word. The first concerns $x_{R}$.
Equations~\eqref{eq:AA} and~\eqref{eq:solution} use a simple zero of $P$ at
an end of the interval on which $x(\gamma)$ moves, which $x(\gamma)$ then
reaches at a real Mino time. That zero need not lie on the stretch of the
orbit one follows. It may lie inside a horizon or at negative $x$, and only
the Mino time at which the continued solution reaches it
enters~\eqref{eq:solution}. On the AdS black hole such a zero is missing only
when the Weierstrass lattice is degenerate, as for a null orbit that tends to
one of the spherical orbits of Sec.~\ref{sec:spherical}, which it approaches
only as $\gamma\to\pm\infty$, or when $P$ drops to a quadratic. The motion
and the quadratures are then evaluated in the elementary limit. If $x$ stays at a multiple zero $x_{c}$ of $P$, as on a
spherical orbit, the radial parts of~\eqref{eq:final} are constant and
contribute their values at $x_{c}$ times $\gamma-\gamma_{0}$. For a
nondegenerate lattice no zero of $P$ is needed at all, since Eqs.~(108)
and~(109) of~\cite{Sarioglu:2026fkx} integrate $1/(x-x_{*})$ from the initial
data of~\eqref{eq:xsol} alone. The same applies to $u_{R}$ and the polar
motion, with $u$ constant at a multiple zero of $Q$. The second case is a
pole at a zero of $P$ or $Q$, where~\eqref{eq:third}
and~\eqref{eq:AA} are not defined. Its coefficient vanishes there, so the
term is simply absent from~\eqref{eq:solution}. Indeed $P(x_{h})$ is
proportional to the square of the scalar $w\cdot\Psi$ that every residue at
$x_{h}$ carries, $Q$ vanishes at an axis only together with the angular
momentum of that axis, and
$Q(u_{\Lambda})=-\Xia\Xib E^{2}u_{\Lambda}(1-u_{\Lambda})/\Lambda$ vanishes
only together with $c_{\theta}$. The third case is a zero of $\bar\Delta$
that is not real. It needs nothing new. Such zeros occur in conjugate pairs, and so do their
$\Wres_{h}$, their $\Omega_{\ph}(x_{h})$ and $\Omega_{\psi}(x_{h})$ and the
corresponding $v_{*}$ of~\eqref{eq:AA}, so the two contributions of a pair
to~\eqref{eq:solution} add to twice a real part.

One structural remark survives with its new ingredients. The radial
logarithms enter $\ph$, $\psi$ and $T$ in the fixed ratios
$\Omega_{\ph}(x_{h})$ and $\Omega_{\psi}(x_{h})$, so at a simple horizon
where~\eqref{eq:Omres} applies the whole contribution of that horizon cancels
from $\ph-\Omega_{\ph}(x_{h})T$ and from $\psi-\Omega_{\psi}(x_{h})T$. The companion remark
of~\cite{Sarioglu:2026fkx,Sarioglu:2026zcu}, that the pole at $u_{\Lambda}$
cancels from $\ph-\Lambda\alpha T$, has no analogue here, since that pole
does not reach the azimuthal angles at all.

\subsection{The affine parameter}\label{sec:affine}

Undoing~\eqref{eq:mino} in the rescaled variables gives
\begin{equation}\label{eq:affine}
\frac{\dd\eta}{\dd\gamma}=\bar\rho_{\mathrm{s}}^{2}
 =x+\bar\chit+s_{3}^{2}
 =x+\delta\,u+\beta^{2}+s_{3}^{2}\,,
\end{equation}
with $\eta=l/r_{0}$ the proper time of the string-frame
metric~\eqref{eq:stringframe} in units of $r_{0}$ for $\eps=-1$, and an
affine parameter of that metric along the ray for $\eps=0$. What this asks for are the quadratures of $x$ and of $u$
themselves. The angles $\ph$ and $\psi$ never need them, and $T$ needs them
only in the ungauged limit. They
are carried out in Sec.~V\,F of~\cite{Sarioglu:2026fkx}, and the coefficients
that appear there, its Eq.~(121), involve nothing but $p_{4}$ and
$q_{4}=\delta^{2}p_{4}$, neither of which any charge touches
by~\eqref{eq:leading}. That section therefore applies word for word, and
each sector is classified on its own. The quadrature of $x$ is of the third
kind when $P$ is a quartic with a nondegenerate lattice, of the second kind
when $P$ is a genuine cubic with a nondegenerate lattice, and elementary when
the lattice is degenerate. The same holds for $u$ and $Q$. Since
$p_{4}=-\Lambda\eps$ and $q_{4}=\delta^{2}p_{4}$, the quartic case is that of
a massive particle with $\Lambda\neq0$, and in the polar sector it needs
$\delta\neq0$ as well. On a bound orbit $\eta$ advances secularly while $x$
and $u$ oscillate.

The three charges reach~\eqref{eq:affine} in two ways, and only two. One is
through $x(\gamma)$, and there only through the coefficients
of~\eqref{eq:Pdef}. The other is the additive constant $s_{3}^{2}$, which is
the same constant that Sec.~\ref{sec:mino} identified as the only trace they
leave on the Mino parameter itself. It shifts $\eta$ linearly in $\gamma$ and
changes nothing else.

\section{Limits and degenerate cases}\label{sec:limits}

Five special cases of the parameters~\eqref{eq:params} are worth
examining. They are the natural check on
Secs.~\ref{sec:metric}--\ref{sec:bw}, and the subsections below treat them
in this order. Equal charges return the solution of~\cite{Chong:2005hr}.
Fewer boosts reduce the family one boost at a time. The ungauged limit
returns the three-charge solution of~\cite{Cvetic:1996xz}. Equal rotations
return the solution of~\cite{Cvetic:2004ny}. The last is the supersymmetric
locus, where $\bar\Delta$ acquires a double zero and the partial
fraction~\eqref{eq:pf} has to be redone.

The first two compare orbits with orbits, those of~\cite{Sarioglu:2026zcu}
and~\cite{Sarioglu:2026fkx}, since these are the members whose geodesics have
already been integrated. The others compare solutions, and what they test is
the parametrization rather than the dynamics.

\subsection{Equal charges: the CCLP black hole}\label{sec:equalcharge}

At $s_{1}=s_{2}=s_{3}=:s$ the solution is the black hole
of~\cite{Chong:2005hr} with the parameters~\eqref{eq:dict}, by
Sec.~\ref{sec:dict}, so the orbits must agree with those
of~\cite{Sarioglu:2026zcu}, and recovering them is a matter of translation.
Besides the dictionary, the translation needs a change of coordinates that
the dictionary does not reach.

The limit itself needs the care of Sec.~\ref{sec:dict}. At equal charges the
$\Di$ of~\eqref{eq:Di} vanish, and with them the first term
of~\eqref{eq:Mcal}, while the coefficients~\eqref{eq:ABC} and the $\Psi_{i}$
lose their index. What is left of~\eqref{eq:Mcal} then has rank one, so
$\Ups_{i}$ of~\eqref{eq:Ups} does not exist there. What survives are the
combinations that actually appear, i.e.\ $\sum_{i}\Psi_{i}\Ups_{i}$ in the
radial potential and the three contractions of $\Ups_{i}$
with~\eqref{eq:ABC} in~\eqref{eq:quad}. Each has a finite limit, and the
limit is confluent, as for the sum in~\eqref{eq:brack}.

The quadratures of~\cite{Sarioglu:2026zcu} are written in the coordinates
of~\cite{Sarioglu:2026fkx}, which rotate at infinity, the two limits
of~\eqref{eq:nonrot} being $\lambda\ca$ and $\lambda\cb$ there. They are
related to ours by Eq.~(15) of~\cite{Sarioglu:2026zcu} with its rotation
parameters, i.e.\ by $\tau=t$, $\ph=\ph_{1}-\lambda\ca\tau$ and
$\psi=\ph_{2}-\lambda\cb\tau$, so that in the Mino parameter~\eqref{eq:mino}
\begin{equation}\label{eq:framequad}
\frac{\dd\tau}{\dd\zeta}=\frac{\dd t}{\dd\zeta}\,,\qquad
\frac{\dd\ph_{1}}{\dd\zeta}
 =\frac{\dd\ph}{\dd\zeta}+\lambda\ca\,\frac{\dd t}{\dd\zeta}\,,\qquad
\frac{\dd\ph_{2}}{\dd\zeta}
 =\frac{\dd\psi}{\dd\zeta}+\lambda\cb\,\frac{\dd t}{\dd\zeta}\,.
\end{equation}
Adding $\lambda\ca$ times the time quadrature to that of $\ph$ returns, up to
an additive constant that is assigned to the radial part, the polar term
$\lambda\ca\,\Xia\Xib E\,\chit/\Dth$, which the azimuthal quadratures
of~\cite{Sarioglu:2026fkx,Sarioglu:2026zcu} carry and ours do not.
Their pole at $\Dth=0$ is therefore a property of their coordinates and not
of the black hole. At a zero of $\bar\Delta$ the residues of the second and
third lines of~\eqref{eq:framequad} are those of~\eqref{eq:final} shifted by
$\lambda\ca$ and $\lambda\cb$ times the residue of the first. The angular
velocities with respect to $t$ of~\cite{Sarioglu:2026zcu} therefore differ
from ours, i.e.\ from $\Omega_{\ph}/r_{0}$ and $\Omega_{\psi}/r_{0}$ with the
ratios~\eqref{eq:Omres}, by $\lambda\ca$ and $\lambda\cb$, as noted there, and
ours are the horizon values themselves.

The polar sector needs a translation as well, since $\ca$ and $\cb$ are not
$a$ and $b$. By~\eqref{eq:dictid}, $\cDth=\Dth/\Nmap^{2}$ and
\begin{equation*}
\check{\chi}=\frac{\chit+d}{\Nmap^{2}}\,,\qquad
d:=\frac{1-\Nmap^{2}}{\lambda}=\Nmap^{2}\ca^{2}-a^{2}=\Nmap^{2}\cb^{2}-b^{2}\,,
\end{equation*}
while the Carter factor of~\cite{Sarioglu:2026zcu} is
$\crhs=\rho_{\mathrm{E}}^{2}/\Nmap^{2}$, so that its Mino parameter
$\check{\zeta}$ obeys $\dd\check{\zeta}=\Nmap^{2}\,\dd\zeta$. Its rescaled
Mino parameter, $\check{\gamma}:=\crad_{0}\check{\zeta}$ with
$\crad_{0}:=\sqrt{2\cM}$, therefore obeys
$\dd\check{\gamma}=\Nmap^{2}\left(\crad_{0}/r_{0}\right)\dd\gamma$. The angular
momenta are the same in the two descriptions, and $E$ is the co-rotating
energy of Eq.~(16) of~\cite{Sarioglu:2026zcu}, formed with $\ca$ and $\cb$. With
these, $\Nmap^{2}$ times the polar equation of~\cite{Sarioglu:2026zcu}, its
Eq.~(45), is~\eqref{eq:thetaeq} with
\begin{equation*}
K=\Nmap^{2}\check{K}+\frac{1-\Nmap^{2}}{\lambda}
 \left(\eps+\frac{\Xia\Xib E^{2}}{\Nmap^{2}}\right),
\end{equation*}
where $\check{K}$ is the separation constant of~\cite{Sarioglu:2026zcu}. The
polar motion $\theta(\zeta)$ is therefore that of~\cite{Sarioglu:2026zcu}, once
$\check{\zeta}$ and $\check{K}$ are expressed through $\zeta$ and $K$.

\subsection{Fewer boosts and the ungauged limit}\label{sec:fewer}

A boost is switched off by sending its $s_{i}$ to zero. This does not in
general remove the corresponding charge. By Eq.~(22) of~\cite{Wu:2011gq} that
charge is $\pi m\mathcal{A}_{i}/2$, and $\mathcal{A}_{i}$ of~\eqref{eq:ABC}
keeps the term $\lambda ab\,s_{j}s_{k}c_{j}c_{k}/(\Xia\Xib)$ at $s_{i}=0$,
with $j$ and $k$ the other two indices. With $s_{3}\to0$ and
$s_{1}$, $s_{2}$ distinct and non-zero, the $\Di$ of~\eqref{eq:Di} stay
finite, and only the diagonal entry $\Di/(2ms_{i}^{2})$ of~\eqref{eq:Mcal} at
$i=3$ diverges, like $s_{3}^{-2}$, while the coefficients~\eqref{eq:ABC} stay
finite. The third row and column of the inverse of~\eqref{eq:Mcal} therefore
vanish, $\Ups_{3}$ of~\eqref{eq:Ups} vanishes like $s_{3}^{2}$, and the
rank-three quadratic form in~\eqref{eq:Vtilde} becomes the rank-two one on
the indices $1$ and $2$. The degrees and the polar sector are untouched, so
Sec.~\ref{sec:bw} applies verbatim. If the string frame is chosen to be that
of the boost switched off, which Sec.~\ref{sec:frames} allows,
$\rho_{\mathrm{s}}^{2}$ of~\eqref{eq:carterS} becomes $\Sig$, the Carter factor
of~\cite{Sarioglu:2026fkx,Sarioglu:2026zcu}, and~\eqref{eq:mino} becomes their
Mino parameter. Switching off a second boost after the first leads to the
same outcome by a different route. With $s_{3}=0$, $D_{2}$ vanishes like
$s_{2}^{2}$ as $s_{2}\to0$, so the diagonal entry at $i=2$ stays finite and
the coefficients~\eqref{eq:ABC} at that index vanish instead. The quadratic form falls to the single square
$\Psi_{1}^{2}/\mathcal{M}_{11}$.

Sending all three $s_{i}$ to zero at a common rate $s$ is different. The
weights $w_{i}$ of~\eqref{eq:brack} diverge like $s^{-2}$, the one-forms
$K_{i}$ of~\eqref{eq:Ki} vanish like $s$, and $\mathcal{M}$ and the
$\Psi_{i}$ vanish like $s^{2}$ and $s$. The two contractions that appear
have finite limits. The quadratic form in~\eqref{eq:Vtilde} tends to
a finite value, independent of the direction of approach, and the charge sum
of~\eqref{eq:brack} tends to a single term,
\begin{equation}\label{eq:collapse}
\sum_{i=1}^{3}w_{i}\,K_{i}\otimes K_{i}\;\longrightarrow\;
\frac{2m}{\Sig}\,\nu\otimes\nu\,,\qquad
\nu:=\frac{\Dth\,\dd t}{\Xia\Xib}
 -\frac{a\sin^{2}\theta\,\dd\ph}{\Xia}
 -\frac{b\cos^{2}\theta\,\dd\psi}{\Xib}\,.
\end{equation}
With $\Omg\to1$, what is left is the metric of~\cite{Hawking:1998kw} in the
non-rotating coordinates of~\eqref{eq:nonrot}, and the orbit equations
reduce to those of~\cite{Sarioglu:2026fkx} under~\eqref{eq:framequad}
with $\ca=a$ and $\cb=b$. The uncharged limit therefore
exists, but it cannot be taken term by term in the parameters
of~\cite{Wu:2011gq}.

When instead $g\to0$, the metric~\eqref{eq:metric} reduces to that of the
three-charge black hole of~\cite{Cvetic:1996xz} without any change of
parameters or coordinates, i.e.\ with rotation parameters $a$ and $b$, the
boosts $\delta_{i}$ of~\eqref{eq:sc} and the coordinates $t$, $r$, $\theta$,
$\ph$ and $\psi$. Whatever the charges, $\bar\Delta=\bar R_{1}\bar R_{2}-x$
is that of~\cite{Myers:1986un}, a quadratic with two zeros. For
$\alpha\beta\neq0$ its positive zeros are the horizons. For $\alpha\beta=0$
one zero is $x=0$, and whether it is a horizon depends on the charges. If all
three $s_{i}$ are nonzero, it is a horizon of finite area, the inner one when
the other zero is positive, as for the static three-charge black hole. If one
of them vanishes, it is not a horizon.
By~\eqref{eq:leading} $P$ and $Q$ are at most cubic, with $p_{3}=E^{2}+\eps$
and $q_{3}=-\delta\left(E^{2}+\eps\right)$, for massive and massless
particles alike. As $g\to0$, the third zero of $\bar\Delta$ recedes to
infinity, and so does the pole $u_{\Lambda}$ of the polar part when
$\delta\neq0$. At $\delta=0$ the polar term is replaced by the constant
of~\eqref{eq:dTeqrot}. The two terms that carry them diverge, their
divergences cancel, and what is left gives the time equation a polynomial
part,
\begin{equation}\label{eq:dTung}
\frac{\dd T}{\dd\gamma}=E\left(x+\bar\chit+1+s_{1}^{2}+s_{2}^{2}+s_{3}^{2}\right)
 +\sum_{h=1}^{2}\frac{\Wres_{h}}{x-x_{h}}\,,
\end{equation}
which at $s_{i}=0$ (for all $i$) is Eq.~(124) of~\cite{Sarioglu:2026fkx}. The
azimuthal lines of~\eqref{eq:final} keep their form, with $\Xia=\Xib=1$ and
two zeros. For $\alpha\beta=0$ the zero $x=0$ is kept in these sums and
in~\eqref{eq:dTung}, and its residues do not vanish in general. There
$\bar R_{1}$ or $\bar R_{2}$ vanishes together with $\bar\Delta$,
so~\eqref{eq:Omres} does not apply, and the azimuthal residues at $x=0$ are
used as they stand. The time coordinate then contains $\int x\,\dd\gamma$ and
$\int u\,\dd\gamma$. These are integrals of the second kind whenever $P$ and
$Q$ are cubics with nondegenerate lattices, which is the generic case, and
they are handled as in Sec.~V\,G of~\cite{Sarioglu:2026fkx}.
Equation~\eqref{eq:dTung} and the azimuthal lines are written for simple
zeros. At the double zero $x_{s}$ of an extremal ungauged black hole,
$\bar\Delta=(x-x_{s})^{2}$. The polynomial part of~\eqref{eq:dTung} stays as
it is. Its two simple poles give way to
$\Uq_{T}(x_{s})/(x-x_{s})^{2}+\Uq_{T}'(x_{s})/(x-x_{s})$, and those of the
azimuthal lines likewise, with $\Uq_{\ph}$ and $\Uq_{\psi}$ in place of
$\Uq_{T}$. The double pole is integrated by~\eqref{eq:doublepole}. In this
limit the coordinates of~\cite{Wu:2011gq} and those
of~\cite{Sarioglu:2026fkx,Sarioglu:2026zcu} coincide.

\subsection{Equal rotations}\label{sec:equalrot}

At $a=b$ the solution is the equal-rotation black hole
of~\cite{Cvetic:2004ny}, with mass parameter $\clpmu$, rotation parameter
$\clpl$, boosts with hyperbolic sines and cosines $\clps_{i}$ and
$\clpc_{i}$, radial coordinate $\clpr$ and radial function $\clpY$. Unlike
the ungauged limit, this one redefines the parameters. With
$\Xi:=\Xia=\Xib$, the map is
\begin{equation}\label{eq:clpmap}
\begin{split}
&\clpmu=2m\varpi\,,\qquad
\clpr^{2}=\frac{r^{2}+a^{2}}{\Xi}+m\left(\varpi-\Gamma\right)\,,\\[4pt]
&\clps_{i}^{2}=\frac{2s_{i}^{2}-\Xi\left(\varpi-\Gamma\right)}
 {2\,\Xi\,\varpi}\,,\qquad
\clps_{i}\,\clpc_{i}=\frac{\mathcal{A}_{i}}{\varpi}\,,\qquad
\clpl\left(\frac{\clpc_{i}\clpS}{\clps_{i}}
 -\frac{\clps_{i}\clpC}{\clpc_{i}}\right)
 =\frac{\mathcal{B}_{i}}{\varpi\,\Xi}\,,
\end{split}
\end{equation}
where each relation in the second line holds for $i=1,2,3$ separately,
$\clpS:=\clps_{1}\clps_{2}\clps_{3}$ and
$\clpC:=\clpc_{1}\clpc_{2}\clpc_{3}$ are the counterparts of $S$ and $C$
of~\eqref{eq:SCPP}, $\mathcal{A}_{i}$ and $\mathcal{B}_{i}$ are those
of~\eqref{eq:ABC} at $a=b$, and
\begin{equation}\label{eq:clpaux}
\begin{split}
\Gamma&:=\frac{1}{\Xi^{3}}\left[\Xi^{2}
 +\left(1-\Xi^{2}\right)\left(C^{2}-\Xi^{2}S^{2}\right)\right]\,,\\[2pt]
\varpi&:=\frac{1}{\Xi^{3}}\sqrt{\left[\Xi^{2}
 -\left(1-\Xi\right)^{2}\left(C^{2}-\Xi^{2}S^{2}\right)\right]^{2}
 +4\,\Xi\left(1-\Xi\right)\Pa^{2}\left(C+\Xi S\right)^{2}}\,,
\end{split}
\end{equation}
with $S$, $C$ and $\Pa=\Pb$ of~\eqref{eq:SCPP}. Under~\eqref{eq:clpmap} the
metric~\eqref{eq:metric} and the potentials~\eqref{eq:gaugepot} at $a=b$
become those of~\cite{Cvetic:2004ny}, with $t$, $\theta$, $\ph$ and $\psi$
unchanged, and the parameter $\breve\gamma$ of~\cite{Cvetic:2004ny}, which
sets the rate at which its coordinates rotate at infinity, vanishes, as
required by~\eqref{eq:nonrot}. The radial functions are related by
$\Dr=\Xi^{3}\clpY$, the right-hand side evaluated at $\clpr^{2}$. The six
relations for $\clps_{i}^{2}$ and $\clps_{i}\clpc_{i}$ in~\eqref{eq:clpmap}
are overdetermined, and they are consistent because
$(2s_{i}^{2}/\Xi+\Gamma)^{2}-4\mathcal{A}_{i}^{2}=\varpi^{2}$ for each $i$.
Likewise, the last relation of~\eqref{eq:clpmap} gives the same $\clpl$ for
$i=1,2,3$. At $g=0$, where $\Xi=\Gamma=\varpi=1$, the map reduces to
$\clpmu=2m$, $\clps_{i}=s_{i}$, $\clpl=a$ and $\clpr^{2}=r^{2}+a^{2}$, so the
boosts and the rotation parameter are redefined only when $g\neq0$.

The case $a=-b$ needs nothing new. Reversing $b$, $\psi$ and the three
$\delta_{i}$ together leaves~\eqref{eq:metric} unchanged and reverses the sign
of each potential~\eqref{eq:gaugepot}, and it takes $a=-b$ to $a=b$.

For the orbits,~\eqref{eq:Mcal} and with it $\Ups_{i}$ of~\eqref{eq:Ups}
are read as their limits as $b\to a$. These exist, since the last term
of~\eqref{eq:Mcal} tends to the derivative of its numerator with respect to
$b^{2}$. With $\delta=0$ one has
$\bar\chit=\alpha^{2}$ and $\Dth=\Xi$, both constant. The radial sector is
untouched. The polar sector turns elementary as in~\cite{Sarioglu:2026fkx},
since $Q$ is a quadratic without charge, so $u(\gamma)$ is the sinusoid of
Eq.~(131) there and $\Fr_{\theta}$ of~\eqref{eq:AA} is replaced by the
elementary expression of its Eq.~(132). In~\eqref{eq:final} the constants
$c_{\theta}$ and $u_{\Lambda}$ diverge together while their ratio
$c_{\theta}/u_{\Lambda}=-\Xi E$ stays finite, so the polar term of the first
line collapses to a constant,
\begin{equation}\label{eq:dTeqrot}
\frac{\dd T}{\dd\gamma}=-\frac{\Xi E}{\Lambda}
 +\sum_{h=1}^{3}\frac{\Wres_{h}}{x-x_{h}}\,,
\end{equation}
which at $s_{i}=0$ (for all $i$) is Eq.~(129) of~\cite{Sarioglu:2026fkx}.
The azimuthal lines of~\eqref{eq:final} keep their form, with
$\Xia=\Xib=\Xi$. The symmetry $\ph\leftrightarrow\psi$,
$\theta\to\pi/2-\theta$ of the metric at $a=b$ gives
$\Omega_{\ph}(x_{h})=\Omega_{\psi}(x_{h})$, so the two angles share their
radial contributions and differ only through their axis terms. The affine
parameter~\eqref{eq:affine} loses its polar quadrature, while
$\dd\eta/\dd\gamma=x+\alpha^{2}+s_{3}^{2}$ keeps the constant $s_{3}^{2}$.
Apart from that constant, the charges reach the quadratures only through
$\Ups_{i}$, as before.
The orbits never need~\eqref{eq:clpmap}, which serves only to identify the
solution with that of~\cite{Cvetic:2004ny}.

\subsection{The supersymmetric limit}\label{sec:bps}

A supersymmetric black hole saturates the bound that supersymmetry places
between its mass and its charges~\cite{Gutowski:2004yv,Kunduri:2006ek}, and
those with three charges and two independent rotations were constructed
directly in~\cite{Kunduri:2006ek}. We take $g>0$ and write
$\bar g:=\sqrt{-\Lambda}=r_{0}g$ for the rescaled coupling, as
in~\cite{Sarioglu:2026zcu}. The mass $M$ and the
angular momenta $J_{a}$ and $J_{b}$ of~\eqref{eq:metric} are given
in~\cite{Wu:2011gq}, its Eqs.~(19)--(21), and its Eq.~(22) gives the three
electric charges as $\pi m\mathcal{A}_{i}/2$, with $\mathcal{A}_{i}$
of~\eqref{eq:ABC}.\footnote{We have checked numerically that these satisfy
the first law along all six parameter directions, with the temperature,
entropy, angular velocities and potentials computed from~\eqref{eq:metric}
and~\eqref{eq:gaugepot}.} The bound is saturated when
\begin{equation}\label{eq:bpsrel}
M=g\left(J_{a}+J_{b}\right)+\frac{\pi m}{2}\sum_{i=1}^{3}\mathcal{A}_{i}\,.
\end{equation}
By Eqs.~(19)--(21) of~\cite{Wu:2011gq}, each of $M$, $gJ_{a}$ and $gJ_{b}$
is $m$ times a function of $ga$, $gb$ and the $s_{i}$, and so is each charge
$\pi m\mathcal{A}_{i}/2$. Equation~\eqref{eq:bpsrel} is therefore one
condition on $ga$, $gb$ and the $s_{i}$ alone. At equal charges and $s>0$,
where $\cq$ of~\eqref{eq:dict} is positive, i.e.\ on the positive-charge
branch of~\cite{Chong:2005hr}, it is their Eq.~(14), which is Eq.~(87)
of~\cite{Sarioglu:2026zcu}, read through the dictionary~\eqref{eq:dict}. At equal charges and equal
rotations $a=b>0$, i.e.\ for the black hole of~\cite{Gutowski:2004yv}, it
reduces to
\begin{equation}\label{eq:bpsGR}
8\bar g^{2}\alpha^{2}\left(2-\bar g^{2}\alpha^{2}\right)s^{6}
 +3\bar g^{2}\alpha^{2}\left(8-3\bar g^{2}\alpha^{2}\right)s^{4}
 +6\bar g^{2}\alpha^{2}s^{2}=1\,,
\end{equation}
a cubic in $s^{2}$ whose coefficients are positive, since
$\Xia=1-\bar g^{2}\alpha^{2}>0$, so that it has exactly one positive root.
Equation~\eqref{eq:bpsGR} sees only $\alpha^{2}$. For $a=b<0$ the angular
momenta change sign, and~\eqref{eq:bpsrel} holds instead with the sign of
its angular-momentum term reversed.

With $ga$, $gb$ and the $s_{i}$ fixed on a solution of~\eqref{eq:bpsrel},
only one value of $m$ gives a black hole in every case we have examined. For every other value $\bar\Delta$ has no positive zero, while at that
value two of its zeros coalesce into a double zero $x_{s}>0$,
\begin{equation}\label{eq:bpsDbar}
\bar\Delta\left(x\right)=\bar g^{2}\left(x-x_{s}\right)^{2}\left(x-x_{3}\right)\,,
\end{equation}
with $x_{3}<0$. The double zero is the degenerate horizon, and the surface
gravity vanishes with $\bar\Delta'(x_{s})$.
Reference~\cite{Lucietti:2023mvj} left open whether the supersymmetric limit
of~\eqref{eq:metric} is the black hole of~\cite{Kunduri:2006ek}. For several supersymmetric black holes
of~\eqref{eq:metric} with three distinct charges and $a^{2}\neq b^{2}$, we have
checked numerically that the three charges, the two angular momenta, the mass
and the horizon area are those that Eqs.~(86)--(92) of~\cite{Kunduri:2006ek}
give for suitable values of their parameters $\mu_{I}$, with their ratio
$\Xib/\Xia$ equal to ours.

A double zero is the one case that~\eqref{eq:pf} and the residues
$\Wres_{h}$ do not cover, both having been written for simple zeros. In their
place,
\begin{equation}\label{eq:bpspf}
\frac{\Uq_{T}\left(x\right)}{\bar\Delta\left(x\right)}
 =\frac{\Xia\Xib E}{\bar g^{2}}
  +\frac{\mathcal{D}_{2}}{\left(x-x_{s}\right)^{2}}
  +\frac{\mathcal{D}_{1}}{x-x_{s}}
  +\frac{\Wres_{3}}{x-x_{3}}\,,
\end{equation}
with $\mathcal{D}_{2}:=\Uq_{T}(x_{s})/[\bar g^{2}(x_{s}-x_{3})]$,
$\mathcal{D}_{1}$ the derivative of $\Uq_{T}(x)/[\bar g^{2}(x-x_{3})]$ at
$x_{s}$, and $\Wres_{3}$ as in~\eqref{eq:pf}. Since
$\dd\Fr_{r}(x_{*};z)/\dd\gamma=1/(x-x_{*})$ holds identically in $x_{*}$,
while $x(\gamma)$ and the origin of $z_{r}$ do not depend on $x_{*}$,
differentiation with respect to $x_{*}$ gives
\begin{equation}\label{eq:doublepole}
\frac{\dd}{\dd\gamma}\left[\frac{\partial\Fr_{r}}{\partial x_{*}}
 \left(x_{*};z\right)\right]=\frac{1}{\left(x-x_{*}\right)^{2}}\,,
\end{equation}
which is Eq.~(91) of~\cite{Sarioglu:2026zcu}. The double pole is therefore
integrated by $\partial\Fr_{r}/\partial x_{*}$ at $x_{*}=x_{s}$, which is
explicit because~\eqref{eq:AA} is and calls for no function beyond $\wp$,
$\zeta_{\mathrm{w}}$ and $\sigma$. The kind does change. Differentiating
$\Pi$ with respect to its parameter brings in $\zeta_{\mathrm{w}}(z)$ itself,
i.e.\ an integral of the second kind, so the double pole adds one to $T$
although $\Lambda\neq0$. For the equal-charge, equal-rotation member, the
black hole of~\cite{Gutowski:2004yv}, the geodesics are integrated
in~\cite{Drawer:2020mpw} in the same three functions, with the same
second-order pole in the time quadrature, their Eqs.~(52) and (53).

The two azimuthal quadratures acquire the same double pole, with
coefficients $\Omega_{\ph}(x_{s})\mathcal{D}_{2}$ and
$\Omega_{\psi}(x_{s})\mathcal{D}_{2}$, since the argument leading
to~\eqref{eq:Omres} used only $\bar\Delta(x_{h})=0$ and $\bar{\mathcal{M}}$
still has rank two at $x_{s}$. At a regular horizon off the axes the
$(\ph,\psi)$ block of $B$ is positive definite, so $B$ has rank two where
$\det B$ vanishes. By the relation between $B$ and $\mathcal{M}$ in
Sec.~\ref{sec:hj}, the two have the same nullity. Their simple-pole coefficients are not in
these ratios, so the double pole cancels from $\ph-\Omega_{\ph}(x_{s})T$ and
from $\psi-\Omega_{\psi}(x_{s})T$, but in general a simple pole at $x_{s}$
remains.

On the branch~\eqref{eq:bpsrel}, what is particular to supersymmetry is the
value of the angular velocities~\eqref{eq:Omres} at the double zero,
\begin{equation}\label{eq:bpsOm}
\Omega_{\ph}\left(x_{s}\right)=\Omega_{\psi}\left(x_{s}\right)=\bar g\,.
\end{equation}
The coordinates of~\cite{Wu:2011gq} do not rotate at infinity,
by~\eqref{eq:nonrot}, so the angular velocities need no shift here, unlike
those in Eq.~(92) of~\cite{Sarioglu:2026zcu}. The generator of the horizon is
thus proportional to $\partial_{t}+g\left(\partial_{\ph}+\partial_{\psi}\right)$,
the Killing vector that supersymmetry builds as a bilinear of the Killing
spinor~\cite{Gutowski:2004yv,Kunduri:2006ek}, and the superradiance
combination~\eqref{eq:superrad} collapses at $x_{s}$ to
\begin{equation}\label{eq:bpsbracket}
E-\bar g\left(\ell_{\ph}+\ell_{\psi}\right)\,.
\end{equation}
Its vanishing has the algebraic form of~\eqref{eq:bpsrel} without the charge
term, written in the conserved quantities of the uncharged test particle. A
particle with $E=\bar g(\ell_{\ph}+\ell_{\psi})$ has $\mathcal{D}_{2}=0$, and
the double poles of $T$, $\ph$ and $\psi$ vanish together. Its radial
polynomial $P$ then also has at least a double zero at $x_{s}$. Indeed, one
eigenvalue of $\bar{\mathcal{M}}$ vanishes at $x_{s}$, and to second order,
since $\det\bar{\mathcal{M}}$ is a multiple of $\bar\Delta$ and the rank is
two. The component of $\Psi$ along its eigenvector is proportional
to~\eqref{eq:bpsbracket} at $x_{s}$, so for this particle it vanishes there,
the last term of the bracket in~\eqref{eq:Pdef} stays finite, and $P$
inherits the double zero of $\bar\Delta$. The particle therefore reaches the
degenerate horizon only asymptotically, if at all.

\section{Spherical orbits of massless particles and the shadow}\label{sec:shadow}

Throughout this section $\eps=0$. The orbits are then the same curves in every
frame of~\eqref{eq:frame}, as Sec.~\ref{sec:degrees} noted, so what follows
holds in the Einstein frame and the string frame alike. The rays that bound
the shadow of the black hole are those that approach orbits of constant
$r$~\cite{Teo:2003ltt,Cvetic:2017zde}. Section~\ref{sec:spherical} finds
these orbits, Sec.~\ref{sec:sky} sets up the sky of an observer at a finite
distance, and Sec.~\ref{sec:shadowsurf} draws the shadow on it.

\subsection{Spherical orbits}\label{sec:spherical}

By~\eqref{eq:req}, a massless particle stays at $r=r_{p}$ if and only if
\begin{equation}\label{eq:sph}
\widetilde{V}\left(r_{p}\right)=-K\,,\qquad
\partial_{r}\widetilde{V}\left(r_{p}\right)=0\,,
\end{equation}
with $\widetilde{V}$ of~\eqref{eq:Vtilde} at $\eps=0$. Outside the horizons
$\Dr\neq0$, so~\eqref{eq:sph} is the statement that the radial function
$\Rcal$ of~\eqref{eq:RTdef} has a zero of multiplicity at least two at
$r_{p}$. At $\eps=0$,
$\widetilde{V}$ is a quadratic form in $E$, $L_{\ph}$ and $L_{\psi}$, and $K$
is the only other constant of the motion. For $E\neq0$ an orbit therefore
depends on the three ratios $L_{\ph}/E$, $L_{\psi}/E$ and $K/E^{2}$ alone. The second
condition of~\eqref{eq:sph} does not involve $K$. It is one quadratic equation
in $L_{\ph}/E$ and $L_{\psi}/E$, i.e.\ a conic in the plane of these two
ratios, and the first condition then fixes $K/E^{2}$ at every point of it. The
spherical orbits therefore generically form a two-parameter family, labeled by $r_{p}$
and by a point on the conic at $r_{p}$. In four dimensions the two conditions
fix both ratios at each radius, and the spherical orbits form a one-parameter
family~\cite{Teo:2003ltt}. The second rotation plane adds the second
parameter.

Not every point of the conic is an orbit. The polar motion must be allowed as
well, i.e.\ $\Tcal(\theta)\geq0$ somewhere in $0\leq\theta\leq\pi/2$, with
$\Tcal$ of~\eqref{eq:RTdef} at $\eps=0$. When $L_{\ph}$ and $L_{\psi}$ are
both nonzero, $\Tcal$ tends to $-\infty$ at both axes, and $\theta$ oscillates
between two zeros of $\Tcal$ inside the interval. In the cases we have
examined, the radii $r_{p}$ at which some point of the conic passes this test
fill a single shell outside the outer horizon, and every spherical orbit in it
is unstable, i.e.\ $\partial_{r}^{2}\widetilde{V}(r_{p})<0$. These are the
orbits that bound the shadow.

The charges enter~\eqref{eq:sph} through the last term of~\eqref{eq:Vtilde}
alone, i.e.\ through the same quadratic form in $\Psi_{i}$ that carries them
in the radial equation. They do not enter the polar condition at all, since
$\Tcal$ carries none.

\subsection{The sky of an observer}\label{sec:sky}

Let the observer sit at $(r_{O},\theta_{O})$ outside the outer horizon, with
$0<\theta_{O}<\pi/2$. Since the black hole is asymptotically AdS, we
follow~\cite{Grenzebach:2014fha} in keeping $r_{O}$ finite. We take the observer with zero angular momentum, i.e.\ the one
whose velocity is orthogonal to $\partial_{\ph}$ and $\partial_{\psi}$, as
in~\cite{Amir:2017slq}. A conformal factor rescales every vector of an
orthonormal basis alike, so the directions on the observer's sky are the same
in every frame of~\eqref{eq:frame}, and we may work with the bracket $\gh$
of~\eqref{eq:brack}. With $B$ of~\eqref{eq:blocks}, the observer's velocity
and an orthonormal basis of its rest space are
\begin{equation}\label{eq:basis}
\begin{split}
&e_{0}:=\frac{\partial_{t}+\omega_{\ph}\partial_{\ph}+\omega_{\psi}\partial_{\psi}}
 {\sqrt{-B_{tt}-\omega_{\ph}B_{t\ph}-\omega_{\psi}B_{t\psi}}}\,,\qquad
e_{1}:=\sqrt{\frac{\Dr}{\Sig r^{2}}}\,\partial_{r}\,,\qquad
e_{2}:=\sqrt{\frac{\Dth}{\Sig}}\,\partial_{\theta}\,,\\[4pt]
&e_{3}:=\frac{\partial_{\ph}}{\sqrt{B_{\ph\ph}}}\,,\qquad
e_{4}:=\frac{B_{\ph\ph}\,\partial_{\psi}-B_{\ph\psi}\,\partial_{\ph}}
 {\sqrt{B_{\ph\ph}\left(B_{\ph\ph}B_{\psi\psi}-B_{\ph\psi}^{2}\right)}}\,,
\end{split}
\end{equation}
where $\omega_{\ph}$ and $\omega_{\psi}$ solve
$B_{tA}+\omega_{\ph}B_{\ph A}+\omega_{\psi}B_{\psi A}=0$ for $A=\ph,\psi$,
and every entry is taken at the observer.

Let a massless particle with constants $E$, $L_{\ph}$, $L_{\psi}$ and $K$
reach the observer. The components of its momentum in this basis,
$p^{0}:=-e_{0}\cdot p$ and $p^{a}:=e_{a}\cdot p$ for $a=1,\dots,4$, follow
from~\eqref{eq:req}, from~\eqref{eq:RTdef} and from the conservation of
$L_{\ph}$ and $L_{\psi}$,
\begin{equation}\label{eq:pcomps}
\begin{split}
&p^{0}=\frac{E-\omega_{\ph}L_{\ph}-\omega_{\psi}L_{\psi}}
 {\sqrt{-B_{tt}-\omega_{\ph}B_{t\ph}-\omega_{\psi}B_{t\psi}}}\,,\qquad
p^{1}=\pm\sqrt{\frac{-K-\widetilde{V}}{\Sig}}\,,\qquad
p^{2}=\pm\sqrt{\frac{\Tcal}{\Sig\,\Dth}}\,,\\[4pt]
&p^{3}=\frac{L_{\ph}}{\sqrt{B_{\ph\ph}}}\,,\qquad
p^{4}=\frac{B_{\ph\ph}L_{\psi}-B_{\ph\psi}L_{\ph}}
 {\sqrt{B_{\ph\ph}\left(B_{\ph\ph}B_{\psi\psi}-B_{\ph\psi}^{2}\right)}}\,,
\end{split}
\end{equation}
all at the observer. Since the particle is massless,
$(p^{0})^{2}=(p^{1})^{2}+(p^{2})^{2}+(p^{3})^{2}+(p^{4})^{2}$. It arrives
from the direction opposite to its spatial momentum. That direction is a point
of the unit three-sphere in the observer's rest space, with components
$(p^{1},-p^{2},-p^{3},-p^{4})/p^{0}$ along the ordered basis
$(-e_{1},e_{2},e_{3},e_{4})$, and we chart it by
\begin{equation}\label{eq:angles}
\frac{\left(p^{1},-p^{2},-p^{3},-p^{4}\right)}{p^{0}}
=\left(\cos\Theta_{1},\,\sin\Theta_{1}\cos\Theta_{2},\,
 \sin\Theta_{1}\sin\Theta_{2}\cos\Theta_{3},\,
 \sin\Theta_{1}\sin\Theta_{2}\sin\Theta_{3}\right),
\end{equation}
with $0\leq\Theta_{1},\Theta_{2}\leq\pi$ and $0\leq\Theta_{3}<2\pi$. Here
$\Theta_{1}$ is the angle between the line of sight and $-e_{1}$, i.e.\ the
direction of the black hole, so that $\Theta_{1}=0$ looks straight at it. Like
the orbits, the three angles depend on the constants of the motion only
through $L_{\ph}/E$, $L_{\psi}/E$ and $K/E^{2}$. Another orthonormal pair in
the plane of $\partial_{\ph}$ and $\partial_{\psi}$, with the same orientation,
would only shift $\Theta_{3}$ by a constant.

This is the construction of~\cite{Grenzebach:2014fha}, carried to five
dimensions with the basis of~\cite{Amir:2017slq}. It departs from the
celestial coordinates of~\cite{Papnoi:2014aaa,Amir:2017slq,Contreras:2020kgy}
in two ways. First,~\eqref{eq:angles} charts the three-sphere with three
angles, whereas the pair of celestial coordinates used there adds $p^{3}$ and
$p^{4}$ into one. Nothing is lost on an axis, the case treated
in~\cite{Contreras:2020kgy}. There one of the two angular momenta vanishes
for every ray that reaches the observer, and the boundary becomes a surface
of revolution, fixed by one of its sections, as Sec.~\ref{sec:shadowsurf}
explains. Second, $r_{O}$ is finite. The
angles still have finite limits as $r_{O}\to\infty$, since every component
in~\eqref{eq:pcomps} falls off like $1/r_{O}$ when $\Lambda<0$.

\subsection{The shadow}\label{sec:shadowsurf}

Let the sources of light lie beyond $r_{O}$, with none between the observer
and the black hole, as in~\cite{Grenzebach:2014fha}. A direction on the sky of
Sec.~\ref{sec:sky} is then dark if the ray that arrives from it, followed
backward from the observer, crosses the outer horizon. The dark directions
form the shadow of the black hole. We take the observer outside the shell of
Sec.~\ref{sec:spherical}, i.e.\ $r_{O}>r_{p}$ for every spherical orbit.
Followed backward, a ray with $p^{1}>0$ moves inward until either
$\Rcal$ of~\eqref{eq:RTdef} vanishes, where it turns back, or it crosses the
outer horizon. A ray with $p^{1}<0$ moves outward, and in the cases we have
examined it does not return. Rays that turn back or move outward end on the
sources, and their directions are bright. The rays that separate the two outcomes are
those along which $\Rcal$ has a double zero between $r_{+}$ and $r_{O}$,
i.e.\ those that approach one of the spherical orbits~\eqref{eq:sph} as they
are followed backward.

Such a ray has $p^{0}>0$ and $p^{1}>0$, i.e.\ the upper sign for $p^{1}$
in~\eqref{eq:pcomps}, and the constants of the motion of its spherical
orbit. That orbit must reach the polar angle of the observer, i.e.\
$\Tcal(\theta_{O})\geq0$, and $\Rcal$ must be positive between $r_{p}$ and
$r_{O}$, so that the ray reaches the observer without turning. With these constants,~\eqref{eq:pcomps}
and~\eqref{eq:angles} give two directions on the sky, one for each sign of
$p^{2}$, and the two coincide when $\Tcal(\theta_{O})=0$. As $r_{p}$ and the
point on the conic of Sec.~\ref{sec:spherical} vary, these directions sweep
out the boundary of the shadow. It is a two-dimensional surface in the
three-sphere of directions, whereas in four dimensions the boundary is a curve
on the two-sphere~\cite{Grenzebach:2014fha}.

\begin{figure}[tbp]
  \centering
  \includegraphics[width=0.96\columnwidth]{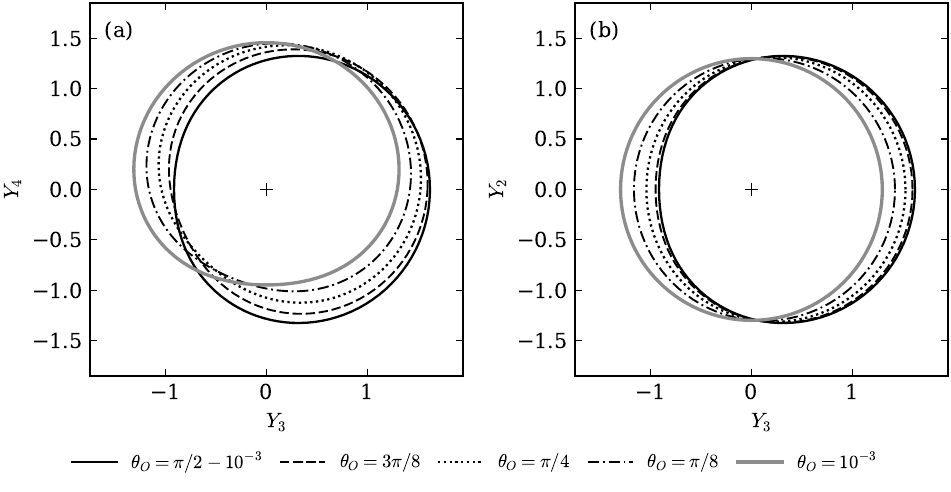}
  \caption{Two sections of the boundary of the shadow through the direction of
    the black hole, in the coordinates~\eqref{eq:stereo}, for $\alpha=1/2$,
    $\beta=7/20$, $\Lambda=-1/4$, $s_{1}=3/10$, $s_{2}=1/2$ and $s_{3}=7/10$.
    The outer horizon is at $r_{+}=0.6072\,r_{0}$, the spherical orbits fill
    the shell $0.858\,r_{0}\leq r_{p}\leq2.235\,r_{0}$, and the observer sits
    at $r_{O}=3r_{0}$ with the five values of $\theta_{O}$ shown. The cross
    marks the direction of the black hole. (a) The plane $Y_{2}=0$ of $e_{3}$
    and $e_{4}$, which contains the common boundary of the two sheets of the
    surface. (b) The plane $Y_{4}=0$ of $e_{2}$ and $e_{3}$. This section is
    symmetric under the reflection $Y_{2}\to-Y_{2}$, which exchanges the two
    sheets. At $\theta_{O}=\pi/2-10^{-3}$ the surface is nearly a surface of
    revolution under the rotations of the plane of $e_{2}$ and $e_{4}$, and
    the solid black curves of (a) and (b) nearly coincide. At
    $\theta_{O}=10^{-3}$ it is nearly one under the rotations of the plane of
    $e_{2}$ and $e_{3}$, and the gray curve of (b) is nearly a circle. Both
    symmetries are exact only in the limit of an axis. Drawn with a Python script
    written with the assistance described in the AI Use Disclosure. The values
    quoted were verified independently.}
  \label{fig:shadow}
\end{figure}

The surface consists of two sheets, one for each sign of $p^{2}$, and the
reflection $p^{2}\to-p^{2}$, i.e.\ $\Theta_{2}\to\pi-\Theta_{2}$, exchanges
them. The sheets meet where $p^{2}=0$, i.e.\ along the directions of the
orbits whose polar motion turns at $\theta_{O}$. The whole surface lies in
the hemisphere $\Theta_{1}<\pi/2$ that faces the black hole. In the cases we
have examined, every great semicircle that starts at $\Theta_{1}=0$ crosses
the surface once, so that the shadow is the part of the sky on the side of
the surface that contains $\Theta_{1}=0$. For the black hole of
Fig.~\ref{fig:shadow} we have also followed rays backward by integrating the
geodesic equations of~\eqref{eq:metric} numerically. Rays whose directions
lie just inside the surface cross the outer horizon, and those just outside
it return to large $r$.

As $\theta_{O}\to\pi/2$ the surface acquires a symmetry. The circles of
$\psi$ shrink there, so that $L_{\psi}\to0$ for every ray that reaches the
observer, as Sec.~\ref{sec:sky} noted. The flow of $\partial_{\psi}$ fixes
the points of the axis and turns the plane of $e_{2}$ and $e_{4}$ into
itself. The surface therefore tends to a surface of revolution, which is fixed
by its section with the hyperplane of $e_{1}$, $e_{2}$ and $e_{3}$, i.e.\ by
the rays with $p^{4}=0$. At equal charges and as $r_{O}\to\infty$ that section
is the boundary of the shadow found in~\cite{Contreras:2020kgy} with
$L_{\psi}=0$, in celestial coordinates read off from the momentum components
in the basis of the observer as in~\cite{Vazquez:2003zm,Amir:2017slq}, once
their radial function is read as the footnote explains and their vertical
coordinate is divided by $\sqrt{\cXib}$.%
\footnote{In~\cite{Contreras:2020kgy}, Eqs.~(23) and (26)--(30) hold with
$\cDr$ read as $\crad^{\,2}\cDr$, as Eqs.~(68)--(75) there require at $g=0$.
Read so also in Eqs.~(49) and (55)--(58), Eqs.~(54) and (58) there
give~\eqref{eq:sph} with $L_{\psi}=0$. Equation~(60) there divides the square
root of the polar function by $\sqrt{g_{22}}$, and $\cDth=\cXib$ on the axis,
so the $\tilde{\alpha}$ and $\tilde{\beta}$ there are the limits as
$r_{O}\to\infty$ of $p^{3}/p^{0}$ and $\sqrt{\cXib}\,|p^{2}|/p^{0}$.} As
$\theta_{O}\to0$ the roles of $\ph$ and $\psi$ are exchanged. At any other
$\theta_{O}$ neither symmetry is present, and no single section fixes the
surface.

The two sections of the surface drawn in Fig.~\ref{fig:shadow} use the
stereographic projection of~\cite{Grenzebach:2014fha} from the direction
opposite to the black hole,
\begin{equation}\label{eq:stereo}
\left(Y_{2},Y_{3},Y_{4}\right):=\frac{2\left(n_{2},n_{3},n_{4}\right)}{1+n_{1}}\,,
\qquad
\left(n_{1},n_{2},n_{3},n_{4}\right):=
\frac{\left(p^{1},-p^{2},-p^{3},-p^{4}\right)}{p^{0}}\,,
\end{equation}
which maps the direction of the black hole to the origin and the hemisphere
$\Theta_{1}<\pi/2$ into the ball of radius $2$. The section of panel~(a) is
nearly symmetric under $Y_{4}\to-Y_{4}$ near $\theta_{O}=\pi/2$ and under
$Y_{3}\to-Y_{3}$ near $\theta_{O}=0$, exactly so only in the limits, and
under neither in between. Near
$\theta_{O}=\pi/2$ both sections are flattened on the side $Y_{3}<0$, from
which the rays with $L_{\ph}>0$ arrive, and near $\theta_{O}=0$ that of
panel~(a) is flattened on the side $Y_{4}<0$, from which those with
$L_{\psi}>0$ arrive. Both angular velocities~\eqref{eq:Omres} at $x_{+}$ are
positive here, so these are the rays that rotate with the black hole.

\section{Discussion and outlook}\label{sec:conclusions}

This paper has integrated the geodesic equations of the rotating black hole
of~\cite{Wu:2011gq} in closed form, with three unequal charges and two unequal
rotation parameters, for massless particles in every frame of~\eqref{eq:frame} and for
massive ones in the string frame~\eqref{eq:stringframe}. The radial and polar
motions, the time coordinate, the two azimuthal angles and the affine
parameter of the string frame are given by the Weierstrass functions $\wp$, $\zeta$ and $\sigma$
alone. The charges are confined to the radial equation of the separated
motion by the identity~\eqref{eq:chargeid}, and the leading
coefficients~\eqref{eq:leading} carry none, so neither the degrees nor,
generically, the class of functions changes with them. What the step from one charge to three costs is a single inversion, of
the matrix~\eqref{eq:Mcal}, whose determinant~\eqref{eq:detM} vanishes only
where $\Dr$ does. That one inversion serves the radial equation and all three
quadratures through the vector~\eqref{eq:Ups}. At each simple horizon at
which $\bar{\mathcal{M}}$ is finite, it has rank two and its adjugate rank
one. That is why the
residues of $T$, $\ph$ and $\psi$ stand in the ratios~\eqref{eq:Omres}, and
why the constants of the motion reach all three only through the
superradiance combination~\eqref{eq:superrad}. The limits of
Sec.~\ref{sec:limits} return the orbits of~\cite{Sarioglu:2026zcu} at equal
charges and those of~\cite{Sarioglu:2026fkx} with the charges switched off.
In the supersymmetric limit two zeros of $\bar\Delta$ merge,
and~\eqref{eq:doublepole} integrates the resulting double pole with the same
three functions.

In five dimensions the spherical orbits of Sec.~\ref{sec:shadow} form a
two-parameter family, one parameter more than in four, and the boundary of the
shadow is a two-dimensional surface in the three-sphere of directions of the
observer. As the observer approaches an axis, the surface tends to a surface
of revolution, which at equal charges and as $r_{O}\to\infty$ is generated by
the curve found in~\cite{Contreras:2020kgy}, read as in
Sec.~\ref{sec:shadowsurf}. Away from the axes no single
curve determines it. Since the black hole is asymptotically AdS, the observer
is kept at a finite distance, as in~\cite{Grenzebach:2014fha}.

Several questions are left open.

The first is the one geodesic case this paper does not reach, a massive
particle in the Einstein frame when the $s_{i}^{2}$ are not all equal and
$a^{2}\neq b^{2}$. Its Carter factor~\eqref{eq:carterE} does not
split~\cite{Davis:2006cs,Chow:2016hdg}, and by
Sec.~\ref{sec:frames} the Einstein-frame metric carries a conformal
Killing--St\"ackel tensor, which separates null orbits but not massive ones.
Whether these orbits admit a fifth constant of the motion of some other kind
is not settled here. A numerical study of their Poincar\'e sections would be
a natural first test. A particle charged under the three gauge
fields~\eqref{eq:gaugepot}, the counterpart of the one treated
in~\cite{Sarioglu:2026zcu}, is the next case. We have not examined whether its
Hamilton--Jacobi equation separates for unequal charges.

The massless Klein--Gordon equation on~\eqref{eq:metric} separates as well,
and it was studied in~\cite{Birkandan:2014vga}. With $E$ replaced by
$r_{0}\omega$, for a frequency $\omega$ conjugate to $t$, and $\ell_{\ph}$ and
$\ell_{\psi}$ by two azimuthal numbers, \eqref{eq:superrad} is the threshold
combination for the local energy flux of
a mode of positive real frequency through the horizon $x_{h}$. Whether such a
mode is amplified depends also on the boundary condition at infinity. The
residues of Sec.~\ref{sec:timesol} are the geodesic counterpart of that local
behavior. Its quasinormal spectrum
and superradiant modes are not treated here. For three distinct charges,
the identification of the supersymmetric limit of~\eqref{eq:metric} with the
black holes of~\cite{Kunduri:2006ek} rests on the numerical comparison of
Sec.~\ref{sec:bps}, and a closed-form map between the two, the counterpart
of~\eqref{eq:clpmap}, is not given here.

The shadow was drawn for an observer outside the shell of spherical orbits.
Inside the shell a ray that approaches a spherical orbit can also reach the
observer moving inward, so both signs of $p^{1}$ can occur on the boundary,
and
the construction has to be adapted. How the surface depends on the charges,
the rotations and the position of the observer has not been explored beyond
Fig.~\ref{fig:shadow}.

Finally, four-charge black holes with equal rotations have recently been
found in five-dimensional supergravity with one more vector
multiplet~\cite{Wu:2026wpa}, and their thermodynamics has been studied
in~\cite{Wu:2026rgx}. We have checked that, on both of their branches, their
AdS solution with a nonzero fourth charge follows by a constant rotation of
the scalars and gauge fields from the one without it. That seed is the black
hole of~\cite{Cvetic:2004ny}, i.e.\ that of~\eqref{eq:metric} at $a=b$ by
Sec.~\ref{sec:equalrot}, with one boost reversed on the second branch. In the notation of~\cite{Wu:2026rgx}, the rotation
conjugates the symmetric $2\times2$ matrix with diagonal entries $X^{1}$,
$X^{2}$ and off-diagonal entry $X^{4}$, and the one formed in the same way
from $F^{1}$, $F^{2}$ and $F^{4}$, by the same constant element of $SO(2)$,
and it leaves $X^{3}$ and $F^{3}$ unchanged. It leaves the metric unchanged
and turns the diagonal matrix of two of the seed charges into a symmetric
matrix with the same eigenvalues, whose off-diagonal entry is the fourth
charge. It also preserves the gauged action, which is given in full
in~\cite{Wu:2026rgx}, and the theory of~\eqref{eq:lagrangian} is the
truncation of that theory with the additional vector multiplet switched off,
with their $g_{0}$ equal to our $g$ and their $X^{i}$ equal to our $1/X_{i}$
for $i=1,2,3$. The rotation therefore carries~\eqref{eq:metric}, for
$a^{2}\neq b^{2}$ as well, to AdS black holes with four charges, two unequal
rotations and the same metric. Their null geodesics are those of this paper,
and so are their massive orbits in the string frame~\eqref{eq:stringframe},
whose conformal factor $X_{3}=1/X^{3}$ the rotation leaves unchanged.

\begin{acknowledgments}
The author is grateful to Ozan Tu\u{g}luk for his intangible support.
\end{acknowledgments}

\section*{Conflicts of Interest}

The author declares no conflicts of interest.

\section*{AI Use Disclosure}

The author used Claude Opus 5.5 (Anthropic) to assist with symbolic and
numerical calculations, derivations and cross-checks, preparation of the
Python script for Fig.~\ref{fig:shadow}, and drafting and revising the
manuscript. OpenAI Codex (GPT-6) assisted with manuscript review and checks of
equations, numerical comparisons, and the figure. The author directed the
work, reviewed the AI-assisted outputs, and verified the reported results
against his own derivations and numerical checks. The author takes
responsibility for the contents of the manuscript.

\section*{Data availability}

The data that support the findings of this article are not publicly
available. The data are available from the author upon reasonable request.
They are the numerical values behind Fig.~\ref{fig:shadow} and behind the
numerical checks reported in Secs.~\ref{sec:bps} and~\ref{sec:shadow}, the
parameter values of the field-equation and first-law checks, and the symbolic
and numerical scripts used to verify the identities and closed forms
reported here. The remaining results are analytic.

\end{document}